\documentclass[twocolumn,aps,prc,superscriptaddress,floatfix,nofootinbib]{revtex4-2}
\usepackage[T1]{fontenc}
\usepackage{hyperref}
\usepackage{dsfont}
\usepackage{mathrsfs}
\usepackage{units}
\usepackage{slashed}
\usepackage{amsmath}
\usepackage{amssymb}
\usepackage{amsbsy}
\usepackage{amsfonts}
\usepackage{nicefrac}
\usepackage{xspace}
\usepackage{subcaption}
\usepackage{orcidlink} 
\usepackage{booktabs}
\usepackage{graphicx}
\usepackage{dcolumn,multirow}
\usepackage{bm}
\usepackage{xcolor}
\usepackage{hyperref}
\hypersetup{
colorlinks=true,
linkcolor=blue,
breaklinks=true,
urlcolor=blue,
citecolor=blue}
\newcommand{\nfr}[2]{\nicefrac{#1}{#2}}

\begin{document}

\title{\boldmath The $^3P_0$ model and $N^*$ and $\Delta^*$ decays into $\Delta(1232)\pi$ and $N\rho$}

\newcommand*{\HISKP}{Helmholtz--Institut f\"ur Strahlen--
                     und Kernphysik, Universit\"at Bonn, 53115 Bonn, Germany}
\newcommand*{\JLAB}{Thomas Jefferson National Accelerator Facility, Newport News, Virginia 23606, USA}

\author{V.D.~Burkert\,\orcidlink{0000-0003-4747-0838}}
\affiliation{\JLAB}
\author{E.~Klempt\,\orcidlink{0000-0003-4179-9405}}
\thanks{Corresponding author: \texttt{klempt@hiskp.uni-bonn.de}}
\affiliation{\JLAB}\affiliation{\HISKP}
\author{A.V.~Sarantsev\,\orcidlink{0000-0001-8072-4276}}
\affiliation{\HISKP}

\date{\today}

\begin{abstract}
We study the decays of nucleon and $\Delta$ resonances into
$\Delta(1232)\pi$ and $N\rho$ in the $^3P_0$ pair-creation model.
The decay amplitude is decomposed into spin-flavor--angular
recoupling coefficients and spatial matrix elements. For pure
$SU(6)\times O(3)$ configurations this decomposition yields ratios
of decay amplitudes that depend only on the spin-flavor and
angular-momentum structure of the decaying state. The cleanest
predictions are obtained for two spin couplings of the same final
state with the same relative orbital angular momentum, since the
spatial matrix element and the phase space then cancel. We derive
characteristic patterns for the negative-parity states $N(1520)$,
$N(1700)$, and $\Delta(1700)$, for the radial excitations
$N(1440)$ and $\Delta(1600)$, for $N(1710)$ and $\Delta(1750)$, for
$N(1680)$ and $N(1720)$, and for the ${}^4 10[56,2_2^+]$ $\Delta$
quartet, and compare them with the full calculation of Capstick and
Roberts and with recent experimental branching fractions.
For pure configurations, spin-flavor recoupling produces a strong
difference between the $N\rho$ decays of $N(1520)$ and $N(1700)$ and
gives an $N\rho/\Delta\pi$ ratio of $N(1520)$ close to the measured
value; this difference is, however, sensitive to small configuration
mixing. At fixed total spin $S=3/2$, the reduced $N\rho/\Delta\pi$
ratios depend only on the $SU(6)$ configuration. A global test of
seven same-channel ratios yields $\chi^2=16.9$ for seven degrees of
freedom and is dominated by $N(1710)$ and $N(1720)$, which deviate
from the pure-state predictions by $2.9\sigma$ and $2.3\sigma$. For
$N(1710)$, the deviation can be removed by sizable mixing with
$N(1440)$.
\end{abstract}

\maketitle

%%%%%%%%%%%%%%%%%%%%%%%%%%%%%%%%%%%%%%%%%%%%%%%%%%%%%%%%%%%%%%%%%%%%%%%%
\section{Introduction}
\label{sec:introduction}

The classification of baryon resonances as three-quark states has a
long history. In the nonrelativistic quark model, the excitation
spectrum is organized approximately according to
$SU(6)\times O(3)$ symmetry. The inclusion of color-hyperfine
interactions by Isgur and Karl provided a successful description of
the low-lying negative- and positive-parity baryons and of the
mixing between states with identical quantum numbers
\cite{Isgur:1978xj,Isgur:1978wd}. Capstick and Isgur extended this
framework to a relativized quark model with QCD-motivated
confinement and spin-dependent interactions \cite{Capstick:1986ter}.
The resulting wave functions and configuration mixings have been
widely used in calculations of baryon masses, electromagnetic
couplings, and strong decays.

Strong decays provide information complementary to the mass
spectrum, because they probe not only the spatial wave functions but
also their spin-flavor structure. A widely used description is the
$^3P_0$ quark-pair-creation model, in which the decay proceeds
through the creation of a $q\bar q$ pair with the quantum numbers of
the vacuum, $J^{PC}=0^{++}$. Le Yaouanc {\it et al.} developed the
model in a form suitable for hadronic decays
\cite{LeYaouanc:1972vsx,LeYaouanc:1973ldf}, and it has since been
applied extensively to meson and baryon decays~\cite{Hey:1974nc,Koniuk:1979vy}. 
For baryons, Capstick and Roberts (C\&R) combined the $^3P_0$ decay mechanism
with relativized quark-model wave functions and calculated $N\pi$
decays~\cite{Capstick:1992th}, quasi-two-body decays into
$\Delta(1232)\pi$ and $N\rho$~\cite{Capstick:1993kb}, and decays into
final states with open strangeness~\cite{Capstick:1998uh}. Their
calculations, summarized in Ref.~\cite{Capstick:2000qj}, 
provided partial-wave decay amplitudes for a large
number of $N^*$ and $\Delta^*$ resonances. At that time, most
experimental knowledge about the two-pion decays stemmed from
bubble chamber experiments. The information was collected by
Manley, Arndt, Goradia, and Teplitz~\cite{Manley:1984jz} who
reported first decompositions of a large number of
$N^*$ and $\Delta^*\to N\rho$ and $\Delta(1232)\pi$ decays
in different spin and orbital-angular-momentum configurations.

$\Delta(1232)\pi$ decays were investigated in the reaction
$\gamma p\to p\pi^0\pi^0$ (see \cite{TAPS:2022ijf} and references therein);
HADES reported data on $\pi^-p$ scattering into $\pi^+\pi^-n$
and $\pi^-\pi^0p$~\cite{HADES:2020kce}, but in a limited mass 
range only. The mass range
was extended by CLAS studying the reaction $\gamma p\to p\pi^+\pi^-$~\cite{CLAS:2024iir}. The data provide extensive information on two-pion
final states, and coupled-channel analyses resolve the decays of
many $N^*$ and $\Delta^*$ resonances into $\Delta(1232)\pi$ and
$N\rho$ into partial waves with definite total spin $S$ and relative
orbital angular momentum $L$~\cite{Sarantsev:2025lik}. The resulting
decay patterns are remarkably selective: some allowed partial waves
carry large branching fractions, whereas others with the same
final-state particles are strongly suppressed. This suggests that
these patterns carry direct information on the spin-flavor structure
of the decaying resonance.

These observations motivate a renewed look at the
spin-flavor--angular structure of the $^3P_0$ decay amplitudes.
Rather than attempting a new calculation of absolute decay widths,
we isolate the recoupling coefficients of pure
$SU(6)\times O(3)$ configurations. This identifies decay ratios
that follow directly from spin, flavor, and angular momentum and
that, in selected cases, are independent of the spatial wave
functions. The cleanest tests are provided by two spin couplings of
the same final state with the same relative orbital angular
momentum, for which the spatial matrix element and phase space
cancel.

We apply this approach to selected low-lying $N^*$ and $\Delta^*$
multiplets and compare the resulting decay patterns with the full
C\&R calculation and with experiment. The comparison separates the
selection patterns imposed by spin-flavor--angular recoupling from
the effects of configuration mixing and of the spatial decay
dynamics.

The paper is organized as follows. Section~\ref{sec:3P0} introduces
the $^3P_0$ model and the decomposition of the decay amplitude into
spin-flavor, angular-momentum, and spatial contributions. In
Sec.~\ref{sec:multiplets} we apply this decomposition to selected
$N^*$ and $\Delta^*$ multiplets and compare the results with the
C\&R calculation and with experiment. Section~\ref{sec:summary}
summarizes our results. The recoupling formalism and the baryon wave
functions are given in Appendices~\ref{app:recoupling}
and~\ref{app:wavefunctions}; the charge-resolved reduced amplitudes
of all states considered are provided as Supplemental
Material~\cite{SM}.

%%%%%%%%%%%%%%%%%%%%%%%%%%%%%%%%%%%%%%%%%%%%%%%%%%%%%%%%%%%%%%%%%%%%%%%%
\section{The $^3P_0$ model}
\label{sec:3P0}

\subsection{Pair creation and decomposition of the decay amplitude}

In the $^3P_0$ model, a strong decay proceeds through the creation of
a $q\bar q$ pair from the vacuum. The pair is a color and flavor
singlet with
\begin{equation}
 S_{q\bar q}=1,\qquad L_{q\bar q}=1,\qquad J_{q\bar q}=0 ,
\end{equation}
and hence carries the vacuum quantum numbers $J^{PC}=0^{++}$.
We use the transition operator in the form of
Refs.~\cite{Capstick:1992th,Capstick:1993kb},
\begin{align}
 T=&-3\gamma\sum_{i,j}\int d{\bf p}_i\,d{\bf p}_j\,
 \delta({\bf p}_i+{\bf p}_j)\,C_{ij}F_{ij}
 \nonumber\\
 &\times\sum_m \langle 1,m;1,{-m}|0,0\rangle\,
 \chi^m_{ij}
 \nonumber\\
 &\times
 {\cal Y}^{-m}_1({\bf p}_i-{\bf p}_j)\,
 b_i^\dagger({\bf p}_i)d_j^\dagger({\bf p}_j) .
\label{eq:3P0operator}
\end{align}
Here $C_{ij}$ and $F_{ij}$ are the color- and flavor-singlet wave
functions of the created pair, $\chi^m_{ij}$ is its spin-triplet
wave function, and the solid harmonic ${\cal Y}_1$ describes the
relative $P$ wave. The pair-creation strength $\gamma$ is the only
free parameter of the operator.

For a decay $A\to B+C$ we write the partial-wave amplitude
schematically as
\begin{equation}
 {\cal A}^{LS}(k)
 =
 \gamma\sum_\alpha
 c_\alpha F_\alpha C_\alpha^{LS} I_\alpha^L(k).
\label{eq:decomposition}
\end{equation}
The index $\alpha$ labels the spin-flavor-spatial components of the
initial baryon wave function, $c_\alpha$ is the coefficient of
component $\alpha$, $F_\alpha$ is the flavor matrix element,
$C_\alpha^{LS}$ contains the spin and angular-momentum recoupling
coefficients, and $I_\alpha^L(k)$ is the spatial overlap integral at
decay momentum $k$. Contributions from different components
$\alpha$ must be added coherently before the amplitude is squared.
Spin-flavor recoupling and spatial structure therefore cannot, in
general, be treated as independent multiplicative factors of a
decay width.

Whenever a single spatial matrix element can be factored out of
Eq.~(\ref{eq:decomposition}), we define the reduced
spin-flavor--angular amplitude
\begin{equation}
 \widetilde{\cal A}^{LS}
 =
 \sum_\alpha c_\alpha F_\alpha C_\alpha^{LS}.
\label{eq:reducedA}
\end{equation}
Throughout this paper, squared reduced amplitudes are summed over
the charge states of the final hadrons, so that they refer to the
total partial width of a given isobar channel.

\subsection{Spin-flavor and angular-momentum recoupling}

The $^3P_0$ operator requires a recoupling of the spins and orbital
angular momenta of the initial baryon, the created $q\bar q$ pair,
and the final baryon and meson. Baryon configurations are labeled
${}^{2S+1}D[\mathcal{N},L^P_N]$, where $S$ is the total quark spin,
$D$ the dimension of the flavor multiplet, $\mathcal{N}$ the dimension
of the $SU(6)$ multiplet, $L$ the total orbital angular momentum,
$P$ the parity, and $N$ the oscillator band. We use the recoupling formula of
C\&R, Eq.~(A2) of Ref.~\cite{Capstick:1992th}, which expresses
$C_\alpha^{LS}$ in terms of Wigner $6j$ and $9j$ symbols. The
explicit expressions and our phase conventions are given in
Appendix~\ref{app:recoupling}.

For mixed-symmetry spin-flavor configurations, components with
different spin and isospin of the spectator quark pair contribute
coherently to the same physical decay, and their relative signs
matter. For a ${}^2 8$ state, for instance, the spectator
configurations with $S_\rho=0$ and $S_\rho=1$ enter with different
spin and flavor coefficients; only their coherent sum determines
$\widetilde{\cal A}^{LS}$. Large enhancements, strong suppressions,
and exact zeros can therefore arise from spin-flavor and
angular-momentum recoupling alone. The spin-flavor wave functions
and the flavor matrix elements are given in
Appendix~\ref{app:wavefunctions}.

\subsection{Spatial matrix elements and clean ratios}

The spatial matrix element depends on the internal wave functions of
the initial and final hadrons and on the decay momentum $k$. We
label the quarks such that quarks 1 and 2 are spectators and quark 3
ends up in the meson. The relative motion of the spectator pair is
then unchanged,
\begin{equation}
 {\bf p}_{\rho A}={\bf p}_{\rho B}.
\label{eq:spectator}
\end{equation}
For a ground-state final baryon, the orthogonality of the
harmonic-oscillator basis selects the components of the initial wave
function in which the spectator pair is in its ground state,
\begin{equation}
 n_{\rho A}=0,\qquad \ell_{\rho A}=0.
\label{eq:HOselection}
\end{equation}
For all states considered here, Eq.~(\ref{eq:HOselection}) leaves a
single spatial component of the initial wave function
(Appendix~\ref{app:wavefunctions}).

This selection is particularly useful for ratios of partial waves
within the same decay channel. If two amplitudes have the same
relative orbital angular momentum $L$ and receive contributions from
the same spatial component, their spatial matrix elements are
identical. The pair-creation strength, the normalization of the
spatial wave functions, and the phase space then cancel, and
\begin{equation}
 \frac{\Gamma_1}{\Gamma_2}
 =
 \frac{|\widetilde{\cal A}_1^{LS}|^2}
      {|\widetilde{\cal A}_2^{LS}|^2}.
\label{eq:cleanratio}
\end{equation}
Such a ratio is a direct test of the spin-flavor--angular structure
of the $^3P_0$ model.

This cancellation does not hold when different final channels or
different orbital angular momenta are compared. With common
oscillator parameters for all baryons and for all mesons, as used by
C\&R~\cite{Capstick:1993kb}, the $N\rho$ and $\Delta\pi$ channels
share the same spatial matrix element as a function of $k$, but it is
evaluated at different decay momenta, and the phase-space factors
differ. A comparison of $P$- and $F$-wave amplitudes likewise retains
the ratio of the corresponding spatial matrix elements.

\subsection{Configuration mixing and partial widths}

Physical baryon states need not be pure $SU(6)$ configurations. If
states with the same $J^P$ mix,
\begin{equation}
 |A\rangle=\sum_i a_i |A_i\rangle ,
\end{equation}
their decay amplitudes, rather than their decay widths, have to be
combined,
\begin{equation}
 {\cal A}^{LS}=\sum_i a_i {\cal A}^{LS}_i .
\label{eq:mixing}
\end{equation}
Configuration mixing can therefore enhance or suppress a decay and
can modify a selection pattern obtained for a pure $SU(6)$ state.

The partial width is obtained after multiplication with the
phase-space factor,
\begin{equation}
 \Gamma_{LS}=\Phi_{LS}(k)\,
              |{\cal A}^{LS}(k)|^2 ,
\label{eq:width}
\end{equation}
see Eq.~(4) of Ref.~\cite{Capstick:1993kb}. For the $\Delta\pi$ and
$N\rho$ channels the finite widths of the $\Delta(1232)$ and of the
$\rho$ have to be taken into account. C\&R treat these channels as
quasi-two-body decays and integrate over the mass distribution of
the unstable daughter hadron [Eq.~(8) of
Ref.~\cite{Capstick:1993kb}].

We therefore distinguish two classes of tests. For two partial waves
of the same final state with the same $L$, Eq.~(\ref{eq:cleanratio})
applies and the comparison with experiment directly tests the
spin-flavor--angular recoupling. For ratios involving different
final states or different values of $L$, we quote the reduced
recoupling result as a reference, but expect spatial matrix elements
and kinematics to modify it.

%%%%%%%%%%%%%%%%%%%%%%%%%%%%%%%%%%%%%%%%%%%%%%%%%%%%%%%%%%%%%%%%%%%%%%%%
\section{Decay patterns of selected baryon multiplets}
\label{sec:multiplets}

We now apply the decomposition of Sec.~\ref{sec:3P0} to selected
$N^*$ and $\Delta^*$ resonances. Our reduced amplitudes are
evaluated for pure $SU(6)\times O(3)$ harmonic-oscillator
configurations. The published C\&R amplitudes, in contrast, were
obtained with the baryon wave functions of the relativized quark
model and contain configuration mixing, the full spatial matrix
elements, and mass-dependent kinematics. The two calculations are
complementary: the reduced amplitudes expose the recoupling
structure, while the C\&R results show how this structure is
modified in a more complete dynamical calculation.

The results are summarized in Table~\ref{tab:3P0comparison} together
with the C\&R predictions and the experimental branching fractions of
Ref.~\cite{Sarantsev:2025lik}. All ratios quoted below were checked
by an independent calculation with explicit quark spin-flavor wave
functions, summed over all charge states of the final hadrons; the
individual amplitudes are given in the Supplemental
Material~\cite{SM}.

\begin{table*}[t]
\caption{\label{tab:3P0comparison}
Reduced $^3P_0$ predictions for pure $SU(6)\times O(3)$
configurations compared with the full calculation of Capstick and
Roberts (C\&R)~\cite{Capstick:1993kb} and with
experiment~\cite{Sarantsev:2025lik}. The C\&R and experimental
columns give the two branching fractions (in \%) entering the ratio,
in the order numerator/denominator. The C\&R values are the squared
decay amplitudes of Ref.~\cite{Capstick:1993kb} divided by the pole
width of Ref.~\cite{Sarantsev:2025lik}; since some model partial widths
exceed the measured total widths, values above 100\% occur.
Their uncertainties combine in quadrature the variation of the C\&R
amplitudes with the resonance mass~\cite{Capstick:1993kb} and the
uncertainty of the pole width; the latter is common to numerator and
denominator and cancels in their ratio. The
$\Delta(1750)$ corresponds to the state listed as $\Delta(1740)$ in
Ref.~\cite{Capstick:1993kb}.
For two $N\rho$ amplitudes with the same $L$, the reduced ratio is a
partial-width ratio. For $N\rho/\Delta\pi$, it is the ratio of
squared spin-flavor--angular amplitudes only.
}
\centering
\renewcommand{\arraystretch}{1.25}
\begin{tabular}{lclccc}
\hline\hline
Resonance & $SU(6)\times O(3)$ & Ratio &
$|\widetilde{\cal A}_1/\widetilde{\cal A}_2|^2$ &
C\&R (\%) & Experiment (\%)\\
\hline
$N(1520)\nfr32^-$
& ${}^{2}8[70,1^-_1]$
& $N\rho(^4S)/\Delta\pi(^4S)$
& $25/12$
& $5.1^{+64.0}_{-4.9}\,/\,29.0^{+18.6}_{-25.1}$
& $24\pm3\,/\,12\pm4$ \\
$N(1700)\nfr32^-$
& ${}^{4}8[70,1^-_1]$
& $N\rho(^4S)/\Delta\pi(^4S)$
& $1/12$
& $0.0\,/\,180.1^{+32.5}_{-27.9}$
& $-^{\,a}\,/\,54\pm8$ \\
$\Delta(1700)\nfr32^-$
& ${}^{2}10[70,1^-_1]$
& $N\rho(^4S)/\Delta\pi(^4S)$
& $2/15$
& $3.9^{+6.6}_{-2.9}\,/\,79.1^{+10.4}_{-10.6}$
& $15\pm4\,/\,23\pm13$ \\[1mm]
$N(1440)\nfr12^+$
& ${}^{2}8[56,0^+_2]$
& $N\rho(^2P)/N\rho(^4P)$
& $49/128$
& $<0.1\,/\,0.1^{+0.4}_{-0.1}$
& $9\pm4\,/\,9\pm4$ \\
$\Delta(1600)\nfr32^+$
& ${}^{4}10[56,0^+_2]$
& $N\rho(^2P)/N\rho(^4P)$
& $1/5$
& $0.1^{+0.4}_{-0.1}\,/\,0.3^{+1.7}_{-0.3}$
& $2\pm2\,/\,5\pm3$ \\[1mm]
$N(1710)\nfr12^+$
& ${}^{2}8[70,0^+_2]$
& $N\rho(^2P)/N\rho(^4P)$
& $1/50$
& $0.1\pm0.1\,/\,8.8^{+6.7}_{-3.9}$
& $6\pm2\,/\,11\pm3$ \\
$\Delta(1750)\nfr12^+$
& ${}^{2}10[70,0^+_2]$
& $N\rho(^2P)/N\rho(^4P)$
& $25/8$
& $14.6^{+24.3}_{-13.5}\,/\,7.6^{+13.4}_{-7.0}$
& $17\pm10\,/\,10\pm8$ \\[1mm]
$N(1680)\nfr52^+$
& ${}^{2}8[56,2^+_2]$
& $N\rho(^4P)/\Delta\pi(^4P)$
& $4/3$
& $7.7^{+2.8}_{-1.9}\,/\,2.2\pm0.3$
& $9\pm4\,/\,9\pm3$ \\
$N(1680)\nfr52^+$
& ${}^{2}8[56,2^+_2]$
& $N\rho(^4F)/\Delta\pi(^4F)$
& $4/3$
& $0.1\pm0.1\,/\,0.2\pm0.1$
& $-^{\,b}\,/\,14\pm6$ \\
$N(1720)\nfr32^+$
& ${}^{2}8[56,2^+_2]$
& $N\rho(^2P)/N\rho(^4P)$
& $245/64$
& $3.8^{+2.8}_{-1.8}\,/\,1.8^{+1.4}_{-0.9}$
& $12\pm5\,/\,17\pm6$ \\[1mm]
$\Delta(1910)\nfr12^+$
& ${}^{4}10[56,2^+_2]$
& $N\rho(^2P)/N\rho(^4P)$
& $2$
& $6.5^{+2.5}_{-1.2}\,/\,1.4^{+0.5}_{-0.3}$
& $5\pm3\,/\,5\pm3$ \\
$\Delta(1920)\nfr32^+$
& ${}^{4}10[56,2^+_2]$
& $N\rho(^2P)/N\rho(^4P)$
& $5/16$
& $10.8^{+6.3}_{-2.4}\,/\,16.8^{+9.6}_{-4.0}$
& $8\pm4\,/\,14\pm5$ \\
$\Delta(1905)\nfr52^+$
& ${}^{4}10[56,2^+_2]$
& $N\rho(^2F)/N\rho(^4F)$
& $5/64$
& $0.2\pm0.1\,/\,0.2\pm0.1$
& $-\,/\,-^{\,c}$ \\
$\Delta(1950)\nfr72^+$
& ${}^{4}10[56,2^+_2]$
& $N\rho(^2F)/N\rho(^4F)$
& $1/3$
& $0.7\pm0.1\,/\,2.1\pm0.4$
& $10\pm5\,/\,-^{\,d}$ \\
\hline\hline
\end{tabular}
\begin{flushleft}
\footnotesize
$^a$\,Not observed in Ref.~\cite{Sarantsev:2025lik}; the PDG
estimate~\cite{ParticleDataGroup:2024cfk} is 32--44\%.\quad
$^b$\,Not determined in Ref.~\cite{Sarantsev:2025lik}; PDG
estimate~\cite{ParticleDataGroup:2024cfk} 2--3\%.\quad
$^c$\,Only $N\rho({}^4P_{5/2})=25\pm10\%$ is reported.\quad
$^d$\,Not required in the fit.
\end{flushleft}
\end{table*}

%-----------------------------------------------------------------------
\subsection{Negative-parity states of the first excitation band}
\label{sec:N1}

We first consider the three $J^P=\nfr32^-$ states
\begin{equation}
\begin{aligned}
 N(1520)\nfr32^-&:\quad {}^2 8[70,1_1^-],\\
 N(1700)\nfr32^-&:\quad {}^4 8[70,1_1^-],\\
 \Delta(1700)\nfr32^-&:\quad {}^2 10[70,1_1^-].
\end{aligned}
\end{equation}
They share the same orbital excitation but differ in their
spin-flavor configuration. We compare the $S$-wave decays
\begin{equation}
 N\rho({}^4S_{3/2})\qquad\text{and}\qquad\Delta\pi({}^4S_{3/2}),
\end{equation}
which both have total spin $S=3/2$ and $L=0$, so that the orbital
recoupling is identical. Defining
\begin{equation}
 R =
 \frac{|\widetilde{\cal A}(N\rho_{{}^4S})|^2}
      {|\widetilde{\cal A}(\Delta\pi_{{}^4S})|^2},
\end{equation}
we obtain
\begin{align}
 R_{N(1520)} &= \frac{25}{12}=2.08 &&(2.0\pm0.7),\nonumber\\
 R_{N(1700)} &= \frac{1}{12}=0.08 &&(\text{$N\rho$ not obs.}),
 \label{eq:N1pattern}\\
 R_{\Delta(1700)} &= \frac{2}{15}=0.13 &&(0.65\pm0.41).\nonumber
\end{align}
The numbers in parentheses are the experimental ratios.

For unmixed states, the factor of 25 between the two nucleon states
is a pure spin-flavor effect. In the ${}^2 8$ configuration, the spectator
components with $(I_\rho,S_\rho)=(0,0)$ and $(1,1)$ both contribute
to $N\rho$, whereas only the $(1,1)$ component contributes to
$\Delta\pi$. In the ${}^4 8$ configuration, the recoupling strongly
suppresses the $N\rho$ amplitude. The ${}^2 10$ state lies in
between.

Experiment shows the same inversion between the two nucleon states.
For $N(1520)$, the measured ratio agrees with the prediction within
its uncertainty. Since the reduced ratio does not contain the
spatial matrix elements and phase-space factors, this agreement may
be partly fortuitous: the $N(1520)$ lies below the nominal $N\rho$
threshold, and the decay proceeds through the low-mass tail of the
$\rho$. In an $S$ wave, however, there is no centrifugal suppression. For $N(1700)$, the
$N\rho({}^4S)$ decay is not observed in
Ref.~\cite{Sarantsev:2025lik}, in line with the predicted strong
suppression; we note that the PDG estimate~\cite{ParticleDataGroup:2024cfk}
is much larger. For $\Delta(1700)$, the measured ratio exceeds the
prediction, but the two are compatible within the large
experimental uncertainty.

The pure-state values are sensitive to small admixtures. We write
\begin{equation}
\begin{aligned}
 |N(1520)\rangle&=\cos\theta\,|{}^2 8\rangle-\sin\theta\,|{}^4 8\rangle,\\
 |N(1700)\rangle&=\sin\theta\,|{}^2 8\rangle+\cos\theta\,|{}^4 8\rangle,
\end{aligned}
\label{eq:N1mixing}
\end{equation}
with the wave functions of Appendix~\ref{app:wavefunctions}. Both
configurations contribute through the same spatial component, so that
the amplitudes combine according to Eq.~(\ref{eq:mixing}) with a
common spatial factor. For $\theta=-6^\circ$, $0^\circ$, and
$+6^\circ$ we obtain
\begin{equation}
\begin{aligned}
 R_{N(1520)}&=3.20,\ 2.08,\ 1.43,\\
 R_{N(1700)}&=0.033,\ 0.083,\ 0.170,\\
 R_{N(1520)}/R_{N(1700)}&=98,\ 25,\ 8.4.
\end{aligned}
\label{eq:N1mixingR}
\end{equation}
A magnitude $|\theta|\approx6^\circ$ is expected for one-gluon
exchange~\cite{Isgur:1978xj}; the sign of $\theta$ depends on the phase
conventions of the wave functions. The factor of 25 thus characterizes
the pure configurations. A mixing of a few degrees changes it by a
factor of three to four, although the inversion between the two states
persists.

%-----------------------------------------------------------------------
\subsection{The radial excitations $N(1440)$ and $\Delta(1600)$}
\label{sec:radial}

\begin{figure}
    \centering
    \includegraphics[width=0.9\linewidth]{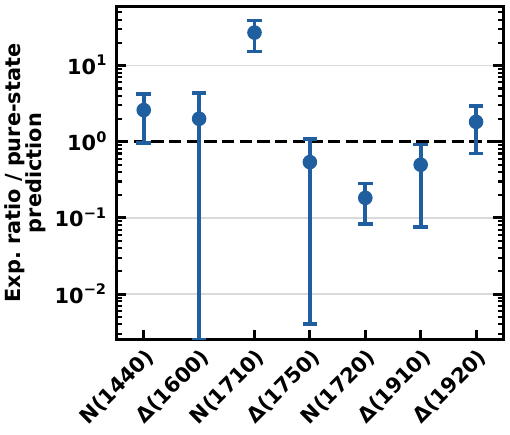}
    \caption{Ratio of $N^*$ and $\Delta^*$ decays into $N\rho$ with 
    the $N$ and $\rho$ spins forming a quartet or doublet compared
    to the ratio of the $^3P_0$ recoupling coefficients.}
    \label{fig:nstar}
\end{figure}

The Roper resonance and its isospin-$\nfr32$ partner are assigned to
\begin{equation}
 N(1440)\nfr12^+:\ {}^2 8[56,0_2^+],\qquad
 \Delta(1600)\nfr32^+:\ {}^4 10[56,0_2^+].
\end{equation}
Both $N\rho$ spin states occur in a relative $P$ wave, so that
Eq.~(\ref{eq:cleanratio}) applies. For the $N(1440)$, the
$S_\rho=0$ and $S_\rho=1$ spectator components interfere
(Appendix~\ref{app:recoupling}); for the $\Delta(1600)$, only
$S_\rho=1$ contributes. The reduced calculation gives
\begin{align}
 \frac{\Gamma[N(1440)\to N\rho({}^2P)]}
      {\Gamma[N(1440)\to N\rho({}^4P)]}
 &=\frac{49}{128}=0.38 &&(1.0\pm0.6),\nonumber\\
 \frac{\Gamma[\Delta(1600)\to N\rho({}^2P)]}
      {\Gamma[\Delta(1600)\to N\rho({}^4P)]}
 &=\frac{1}{5}=0.20 &&(0.40^{+0.5}_{-0.4}).
 \label{eq:radial}
\end{align}
Both experimental ratios are compatible with the predictions. The
full C\&R calculation reproduces the pure-state ratios: its amplitudes give
$0.38$ and $0.20$, respectively. Figure~\ref{fig:nstar}
compares the experimental ratio to the prediction. The
small absolute C\&R branching fractions reflect the proximity of the
$N\rho$ threshold and the node of the radial wave function, not the
spin structure. 
%-----------------------------------------------------------------------
\subsection{The $N(1710)$ and $\Delta(1750)$ in the $[70,0_2^+]$ multiplet}
\label{sec:70radial}

We assign
\begin{equation}
 N(1710)\nfr12^+:\ {}^2 8[70,0_2^+],\qquad
 \Delta(1750)\nfr12^+:\ {}^2 10[70,0_2^+].
\end{equation}
The mixed-symmetry spatial wave functions are
\begin{equation}
 {\cal M}_S=
 \frac{1}{\sqrt2}
 \left(\phi_{01,00}-\phi_{10,00}\right),
 \qquad
 {\cal M}_A=\phi_{00,11},
\end{equation}
in the notation $\phi_{n_\rho n_\lambda,\ell_\rho\ell_\lambda}$, see
Appendix~\ref{app:wavefunctions}. The spectator
condition~(\ref{eq:HOselection}) selects the $\phi_{01,00}$
component of ${\cal M}_S$; ${\cal M}_A$ does not contribute. All
three $P$-wave decays
\begin{equation}
 \Delta\pi({}^4P_{1/2}),\qquad
 N\rho({}^2P_{1/2}),\qquad
 N\rho({}^4P_{1/2})
\end{equation}
thus receive contributions from the same spatial component.

For the $N(1710)$, the recoupling coefficients give
\begin{equation}
 |\widetilde{\cal A}(\Delta\pi_{{}^4P})|^2:
 |\widetilde{\cal A}(N\rho_{{}^2P})|^2:
 |\widetilde{\cal A}(N\rho_{{}^4P})|^2
 =
 1:\frac1{24}:\frac{25}{12}.
\label{eq:N1710-pattern}
\end{equation}
The recoupling favors $N\rho({}^4P)$ over $\Delta\pi({}^4P)$, and it
almost forbids $N\rho({}^2P)$: the clean same-channel ratio is
$N\rho({}^2P)/N\rho({}^4P)=1/50$. Experimentally, this ratio is
$0.55\pm0.23$, which deviates from the pure-state prediction by
$2.9\sigma$ (Sec.~\ref{sec:global}).
The full C\&R calculation, in turn, reverses the hierarchy between
$\Delta\pi$ and $N\rho$; it gives 124.7\%, 0.1\%, and 8.8\% for the
three branching fractions. This difference demonstrates the
importance of the spatial matrix elements. Their effect is
particularly pronounced here, since the $N\rho$ channel opens close
to the $N(1710)$ mass and the radially excited wave function has a
node, so that the overlap varies rapidly with the decay momentum.

Configuration mixing offers a further explanation. For two-state
mixing with the $N(1440)$,
\begin{equation}
\begin{aligned}
 |N(1440)\rangle&=\cos\theta\,|{}^2 8[56,0_2^+]\rangle
                 -\sin\theta\,|{}^2 8[70,0_2^+]\rangle,\\
 |N(1710)\rangle&=\sin\theta\,|{}^2 8[56,0_2^+]\rangle
                 +\cos\theta\,|{}^2 8[70,0_2^+]\rangle,
\end{aligned}
\end{equation}
both configurations contribute through the component $\phi_{01,00}$,
so that the spatial matrix element still cancels in the ratio
$r=\Gamma[N\rho({}^2P)]/\Gamma[N\rho({}^4P)]$. The ${\cal M}_S$ term
enters the $70$-plet wave function with an additional factor
$1/\sqrt2$, and the amplitudes given in the Supplemental Material~\cite{SM} give
\begin{equation}
\begin{aligned}
 r_{N(1440)}(\theta)&=
 \frac{(7\cos\theta-\sqrt2\sin\theta)^2}
      {2\,(8\cos\theta-5\sqrt2\sin\theta)^2},\\
 r_{N(1710)}(\theta)&=
 \frac{(7\sin\theta+\sqrt2\cos\theta)^2}
      {2\,(8\sin\theta+5\sqrt2\cos\theta)^2}.
\end{aligned}
\label{eq:RoperMixing}
\end{equation}
For $|\theta|<45^\circ$, the measured $N(1710)$ ratio is reproduced at
$\theta\approx-30^\circ$, corresponding to an admixture
$\sin^2\theta\approx0.25$. At this angle $r_{N(1440)}=0.21$, which is
$1.7\sigma$ from experiment. The combined $\chi^2$ of the two ratios
decreases from $10.0$ at $\theta=0$ to $3.0$. The sign of $\theta$ again
depends on the phase conventions. Mixing with other $\nfr12^+$ states
of the second band is not included and may also contribute.

For the $\Delta(1750)$, the recoupling coefficients give
\begin{equation}
 |\widetilde{\cal A}(\Delta\pi_{{}^4P})|^2:
 |\widetilde{\cal A}(N\rho_{{}^2P})|^2:
 |\widetilde{\cal A}(N\rho_{{}^4P})|^2
 =
 1:\frac5{12}:\frac2{15},
\label{eq:D1750-pattern}
\end{equation}
and hence
\begin{equation}
 \frac{|\widetilde{\cal A}(N\rho_{{}^2P})|^2}
      {|\widetilde{\cal A}(N\rho_{{}^4P})|^2}
 =\frac{25}{8} \qquad (1.7\pm1.7).
\end{equation}
Here, $\Delta\pi({}^4P)$ is the strongest coupling, followed by
$N\rho({}^2P)$, while $N\rho({}^4P)$ is suppressed. Experiment
follows this hierarchy: the measured branching fractions are
$32\pm10\%$, $17\pm10\%$, and $10\pm8\%$. The ratios to
$\Delta\pi$, $0.53\pm0.35$ and $0.31\pm0.27$, are compatible with
the reduced values $5/12$ and $2/15$, although these cross-channel
comparisons are subject to the caveats of Sec.~\ref{sec:3P0}.
The full C\&R calculation, in which this state is listed as
$\Delta(1740)$, yields branching fractions of $68.6\%$, $14.6\%$,
and $7.6\%$ for the three decays, i.e., the same hierarchy, with
$N\rho({}^2P)/N\rho({}^4P)=1.9$ between the pure-state value and
experiment.

%-----------------------------------------------------------------------
\subsection{The $N(1680)$ and $N(1720)$}
\label{sec:N1680}

The $N(1680)\nfr52^+$ and $N(1720)\nfr32^+$ are assigned to
\begin{equation}
 N(1680)\nfr52^+,\ N(1720)\nfr32^+:
 \qquad {}^2 8[56,2_2^+] ,
\end{equation}
with $L_A=2$ and $S_A=1/2$. Of the symmetric spatial wave function
(Appendix~\ref{app:wavefunctions}), only the component
$\phi_{00,02}$ survives the spectator condition.

For the $N(1720)$, both $N\rho$ spin states occur in a relative
$P$ wave. The reduced calculation gives
\begin{equation}
 \frac{\Gamma[N(1720)\to N\rho({}^2P)]}
      {\Gamma[N(1720)\to N\rho({}^4P)]}
 =
 \frac{245}{64}
 =3.83
 \qquad (0.71\pm0.39).
\label{eq:N1720ratio}
\end{equation}
This is a clean test: the two amplitudes have the same final
channel, the same orbital angular momentum, and the same spatial
component, so that the spatial matrix element and phase space cancel.
The flavor factors do not cancel individually, but enter coherently
through the two spectator components, exactly as for the $N(1440)$.
The full C\&R calculation retains the predicted hierarchy, although
less strongly (2.1), whereas the measured central values have the
opposite ordering.
The deviation from the pure-state prediction amounts to $2.3\sigma$
(Sec.~\ref{sec:global}), the largest among the $[56,2_2^+]$ states.

For the $N(1680)$, angular momentum forbids $N\rho({}^2P_{5/2})$,
while $N\rho({}^4P_{5/2})$, $N\rho({}^2F_{5/2})$, and
$N\rho({}^4F_{5/2})$ are allowed. We compare the $S=3/2$ amplitudes
with the $\Delta\pi$ amplitudes of the same $L$,
\begin{equation}
 R' =
 \frac{|\widetilde{\cal A}(N\rho_{{}^4P})|^2}
      {|\widetilde{\cal A}(\Delta\pi_{{}^4P})|^2},
 \qquad
 R'' =
 \frac{|\widetilde{\cal A}(N\rho_{{}^4F})|^2}
      {|\widetilde{\cal A}(\Delta\pi_{{}^4F})|^2}.
\end{equation}
The reduced calculation gives
\begin{equation}
 R'_{N(1680)}=R''_{N(1680)}=\frac43 .
\label{eq:N1680ratios}
\end{equation}
The equality follows from the spin structure: in both channels the
final state has $S=3/2$, and for fixed $S$ the orbital recoupling is
the same for $N\rho$ and $\Delta\pi$, so that the ratio is
independent of $L$. Since $N\rho$ and $\Delta\pi$ are different
channels, however, their spatial matrix elements and phase-space
factors do not cancel.
Equation~(\ref{eq:N1680ratios}) is a special case of the general
relation derived in Sec.~\ref{sec:universal}.

The experimental $P$-wave ratio, $R'=1.0\pm0.6$, agrees with the
prediction. In the $F$ wave the situation is very different: the
$\Delta\pi({}^4F)$ branching fraction is $14\pm6\%$, while
$N\rho({}^4F)$ is not determined in Ref.~\cite{Sarantsev:2025lik} and
estimated at 2--3\% by the PDG~\cite{ParticleDataGroup:2024cfk}, so that $R''\approx0.2$. This
suppression has a natural kinematic explanation. The $N(1680)$ lies
below the nominal $N\rho$ threshold, so the decay proceeds through the
low-mass tail of the $\rho$ with small decay momenta, and an $F$-wave
amplitude is suppressed far more strongly than a $P$-wave amplitude.
The $\Delta\pi$ decay, in contrast, has a momentum of about
$370$\,MeV. The C\&R calculation, which includes these effects,
indeed predicts a very small $N\rho({}^4F)$ branching fraction.
The $N(1680)$ thus illustrates that cross-channel ratios at higher
$L$ are dominated by kinematics rather than by recoupling.

%-----------------------------------------------------------------------
\subsection{The ${}^4 10[56,2_2^+]$ $\Delta$ quartet}
\label{sec:quartet}

\begin{figure}
    \centering
    \includegraphics[width=0.9\linewidth]{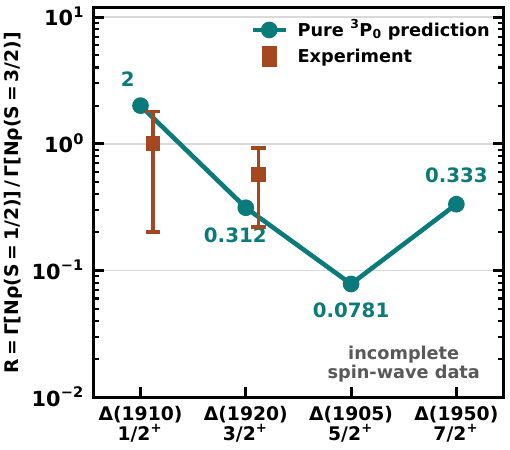}
    \caption{Ratio of $\Delta^*$ decays into $N\rho$ with 
    the $N$ and $\rho$ spins forming a quartet or doublet compared
    to the ratio of the $^3P_0$ recoupling coefficients.}
    \label{fig:quartet}
\end{figure}

A particularly transparent test of angular-momentum recoupling is
provided by
\begin{equation}
 \Delta(1910)\nfr12^+,\
 \Delta(1920)\nfr32^+,\
 \Delta(1905)\nfr52^+,\
 \Delta(1950)\nfr72^+ ,
\end{equation}
assigned to the ${}^4 10[56,2_2^+]$ configuration. The four states
have the same quark spin $S_A=3/2$ and the same symmetric spatial
wave function; they differ only in the coupling of $L_A=2$ and
$S_A=3/2$ to $J_A$. For each state, two $N\rho$ spin amplitudes with
the same relative orbital angular momentum can be compared,
\begin{equation}
 \hat R=
 \frac{|\widetilde{\cal A}(N\rho_{S=1/2})|^2}
      {|\widetilde{\cal A}(N\rho_{S=3/2})|^2}.
\end{equation}
Since there is only one spin-flavor component, the spatial and
flavor factors cancel in $\hat R$. Evaluating the C\&R recoupling
formula for pure configurations gives the values listed in
Table~\ref{tab:3P0comparison}. 
The experimental ratios are compared to the predictions in Figure~\ref{fig:quartet}.

The ratio $\hat R$ varies by a factor of about 26 within the quartet,
although all four states have the same spin, flavor, and spatial
wave function. This variation is generated entirely by
angular-momentum recoupling.

Experimentally, the two $N\rho$ spin components of the
$\Delta(1910)$ have equal central values, $\hat R_{\rm exp}=1.0\pm0.8$,
compatible with the prediction. For the $\Delta(1920)$, the
$S=3/2$ component is the larger one, as predicted; the measured ratio
$\hat R_{\rm exp}=0.57\pm0.35$ is compatible with $5/16=0.31$.
For the $\Delta(1905)$, Ref.~\cite{Sarantsev:2025lik} reports $N\rho$
decays only in the ${}^4P_{5/2}$ wave ($25\pm10\%$), so the $F$-wave
prediction cannot be tested. For the $\Delta(1950)$, only the
$S=1/2$ amplitude is reported ($10\pm5\%$); the $S=3/2$ amplitude,
predicted to be three times larger, was not required in the fit.
Taken at face value, this contradicts the prediction; since no upper
limit is given, we do not regard it as conclusive.

The full C\&R calculation does not in general preserve the
pure-state ratios, although it reproduces the $\Delta(1950)$ value
almost exactly ($0.32$ versus $1/3$). For the $\Delta(1910)$ and
$\Delta(1920)$, C\&R obtain $4.6$ and $0.65$ instead of $2$ and
$0.31$. This is not a contradiction: we evaluate the C\&R recoupling
formula for pure harmonic-oscillator configurations, whereas the
published C\&R amplitudes were calculated with the wave functions of
the relativized quark model, which include configuration mixing,
and with the complete decay dynamics.

%-----------------------------------------------------------------------
\subsection{Universal $N\rho/\Delta\pi$ ratios}
\label{sec:universal}

The pair-creation operator acts on the quark spins as a tensor of
rank one. The Wigner--Eckart theorem in spin space therefore separates
the reduced amplitude for a final state of total spin $S$ into
\begin{equation}
 \widetilde{\cal A}^{LS}_{J}
 =
 G(L_A,S_A,J;L,S)\;
 {\cal W}_S(\text{configuration},\text{channel}).
\label{eq:universal}
\end{equation}
The factor $G$ contains the complete dependence on $L_A$, $J$, and
$L$ and is the same for all final channels with the same $S$. The
reduced matrix element ${\cal W}_S$ depends only on the spin-flavor
configuration of the initial state and on the final channel. Both
$N\rho$ and $\Delta\pi$ occur with $S=3/2$, so that $G$ cancels in
\begin{equation}
 \frac{|\widetilde{\cal A}[N\rho({}^4L_J)]|^2}
      {|\widetilde{\cal A}[\Delta\pi({}^4L_J)]|^2}
 =
 \frac{|{\cal W}_{3/2}(N\rho)|^2}{|{\cal W}_{3/2}(\Delta\pi)|^2}.
\label{eq:universalratio}
\end{equation}
This ratio is the same for all $J$, $L_A$, and $L$ of a given
configuration. The five values are listed in
Table~\ref{tab:universal}; they hold for all 20 partial waves of
the Supplemental Material~\cite{SM} in which both channels occur. The two
${}^2 8$ values differ because the $\rho\rho$ and $\lambda\lambda$
spin-flavor components have opposite relative signs in the $56$- and
$70$-plets. As in Sec.~\ref{sec:3P0}, these are ratios of reduced
amplitudes and not of partial widths.

\begin{table}[b]
\caption{\label{tab:universal}
Reduced ratio $|\widetilde{\cal A}[N\rho({}^4L_J)]|^2/
|\widetilde{\cal A}[\Delta\pi({}^4L_J)]|^2$ for the spin-flavor
configurations considered in this paper.}
\renewcommand{\arraystretch}{1.3}
\begin{tabular}{lcl}
\hline\hline
Configuration & Ratio & States\\
\hline
${}^2 8[56]$  & $4/3$   & $N(1440)$, $N(1680)$, $N(1720)$\\
${}^4 10[56]$ & $8/15$  & $\Delta(1600)$, $\Delta(1910)$, $\Delta(1920)$,\\
              &         & $\Delta(1905)$, $\Delta(1950)$\\
${}^2 8[70]$  & $25/12$ & $N(1520)$, $N(1710)$\\
${}^4 8[70]$  & $1/12$  & $N(1700)$\\
${}^2 10[70]$ & $2/15$  & $\Delta(1700)$, $\Delta(1750)$\\
\hline\hline
\end{tabular}
\end{table}

Within a multiplet, the dependence on $J$ resides in $G$ alone. For
the ${}^4 10[56,2_2^+]$ quartet, the squared reduced ${}^4P$ amplitudes
of $\Delta(1910)$, $\Delta(1920)$, and $\Delta(1905)$ are in the ratio
$5:16:21$, for $N\rho$ and for $\Delta\pi$ alike.

%-----------------------------------------------------------------------
\subsection{Global test of the same-channel ratios}
\label{sec:global}

The experimental uncertainties of the same-channel ratios are large,
and the ratio of two branching fractions is not Gaussian distributed
when the denominator has a large relative uncertainty. We therefore
test the prediction $B_1=r\,B_2$ directly with the pull
\begin{equation}
 {\cal P}=\frac{B_1-r\,B_2}{\sqrt{\sigma_1^2+r^2\sigma_2^2}} ,
\label{eq:pull}
\end{equation}
where $B_{1,2}$ are the measured branching fractions with
uncertainties $\sigma_{1,2}$ and $r$ is the pure-state ratio.
Correlations between $B_1$ and $B_2$ are not available and are
neglected. The results are given in Table~\ref{tab:pulls}.

\begin{table}[b]
\caption{\label{tab:pulls}
Test of the same-channel $N\rho$ ratios with the pull of
Eq.~(\ref{eq:pull}). $B_1/B_2$ are the measured branching fractions
(in \%)~\cite{Sarantsev:2025lik} for $S=1/2$ and $S=3/2$.}
\renewcommand{\arraystretch}{1.3}
\begin{tabular}{lccc}
\hline\hline
Resonance & $B_1/B_2$ (\%) & $r$ & ${\cal P}$\\
\hline
$N(1440)\nfr12^+$      & $9\pm4\,/\,9\pm4$    & $49/128$ & $+1.3$\\
$\Delta(1600)\nfr32^+$ & $2\pm2\,/\,5\pm3$    & $1/5$    & $+0.5$\\
$N(1710)\nfr12^+$      & $6\pm2\,/\,11\pm3$   & $1/50$   & $+2.9$\\
$\Delta(1750)\nfr12^+$ & $17\pm10\,/\,10\pm8$ & $25/8$   & $-0.5$\\
$N(1720)\nfr32^+$      & $12\pm5\,/\,17\pm6$  & $245/64$ & $-2.3$\\
$\Delta(1910)\nfr12^+$ & $5\pm3\,/\,5\pm3$    & $2$      & $-0.7$\\
$\Delta(1920)\nfr32^+$ & $8\pm4\,/\,14\pm5$   & $5/16$   & $+0.8$\\
\hline\hline
\end{tabular}
\end{table}

The seven ratios give $\chi^2=16.9$ for seven degrees of freedom,
corresponding to a probability of $p=0.018$. The excess is carried by
$N(1710)$ and $N(1720)$. Without these two states,
$\chi^2=3.5$ for five degrees of freedom ($p=0.63$). Including the
$N(1440)$--$N(1710)$ mixing angle of Eq.~(\ref{eq:RoperMixing}) as a
free parameter lowers the total to $\chi^2=9.9$ for six degrees of
freedom ($p=0.13$); the $N(1720)$ then remains the largest single
deviation.

%%%%%%%%%%%%%%%%%%%%%%%%%%%%%%%%%%%%%%%%%%%%%%%%%%%%%%%%%%%%%%%%%%%%%%%%
\section{Summary}
\label{sec:summary}

We have investigated the decays of selected $N^*$ and $\Delta^*$
resonances into $\Delta(1232)\pi$ and $N\rho$ in the $^3P_0$
pair-creation model. Rather than calculating absolute decay widths,
we have separated the transition amplitudes into
spin-flavor--angular and spatial parts. This decomposition
identifies decay patterns that follow directly from the internal
symmetry of the baryon wave functions.

For pure $SU(6)\times O(3)$ configurations, several simple results
follow. The negative-parity $N(1520)$ and $N(1700)$ have the same
orbital wave function but belong to the ${}^2 8$ and ${}^4 8$
spin-flavor configurations. Their reduced $N\rho({}^4S)/\Delta\pi({}^4S)$
ratios, $25/12$ and $1/12$, differ for pure states by a factor of 25
as a consequence of spin-flavor recoupling.
A mixing angle of $\pm6^\circ$ changes this factor to values between
8 and 98. Experiment shows the same inversion; for the $N(1520)$, the measured ratio
$2.0\pm0.7$ agrees with the prediction.

The cleanest tests are ratios of two spin couplings within the same
$N\rho$ partial wave, for which spatial matrix element and phase
space cancel. We obtain $49/128$ for $N(1440)$, $1/5$ for
$\Delta(1600)$, $25/8$ for $\Delta(1750)$, $1/50$ for $N(1710)$, and
$245/64$ for $N(1720)$. The first three are compatible with
experiment within the sizable uncertainties, and the full C\&R
calculation reproduces the values for $N(1440)$ and $\Delta(1600)$
almost exactly.
For $N(1710)$ and $N(1720)$, the measured branching fractions deviate
from the pure-state predictions by $2.9\sigma$ and $2.3\sigma$. The
seven ratios give $\chi^2=16.9$ for seven degrees of freedom
($p=0.018$), compared with $\chi^2=3.5$ for five degrees of freedom
without these two states. A mixing angle of about $-30^\circ$ between
$N(1440)$ and $N(1710)$ removes the deviation of the $N(1710)$.

A particularly transparent sequence is obtained for the
${}^4 10[56,2_2^+]$ $\Delta$ quartet. The pure-state predictions for
$N\rho(S=1/2)/N\rho(S=3/2)$, namely $2$, $5/16$, $5/64$, and $1/3$
for $J=\nfr12$ to $\nfr72$, vary by a factor of about 26 although the four
states differ only in the coupling of $L_A=2$ and $S_A=3/2$. The
measured ratios for $\Delta(1910)$ and $\Delta(1920)$ are compatible
with the predictions; for $\Delta(1905)$ and $\Delta(1950)$ the
experimental $F$-wave information is incomplete.

Ratios between different channels or different orbital angular
momenta are more strongly affected by kinematics. The $N(1680)$
shows this clearly: the reduced $N\rho/\Delta\pi$ ratio is $4/3$ in
both the $P$ and the $F$ wave; the $P$-wave ratio agrees with
experiment, while the $F$-wave $N\rho$ decay is strongly suppressed
because the $N(1680)$ lies below the nominal $N\rho$ threshold.
This equality is an example of a general result: at fixed total spin
$S=3/2$, the reduced $N\rho/\Delta\pi$ ratio depends only on the
spin-flavor configuration and takes the five values of
Table~\ref{tab:universal}.

Differences between our reduced ratios and the published C\&R
results are not inconsistent: we evaluate the C\&R recoupling
formula, Eq.~(A2) of Ref.~\cite{Capstick:1992th}, for pure
harmonic-oscillator configurations, whereas the published amplitudes
include configuration mixing and the complete spatial decay dynamics.
For several states close to the $N\rho$ threshold, the absolute
C\&R branching fractions are considerably smaller than the measured
ones.

Overall, the spin-flavor--angular recoupling structure of the $^3P_0$
model accounts for several prominent features of the observed decay
patterns, most strikingly the inversion between $N(1520)$ and
$N(1700)$.
The deviations found for $N(1710)$ and $N(1720)$ suggest that
configuration mixing and spatial decay dynamics are important in these
cases. Decay patterns resolved by spin and orbital angular
momentum thus contain information that is lost when only total
branching fractions are considered, and they provide useful
constraints on the $SU(6)\times O(3)$ classification and on the
configuration mixing of baryon resonances.

\begin{acknowledgments}  
Authored by SURATech, LLC under Contract No. 89243126CSC000213. The U.S. Government retains a non-exclusive, paid-up, irrevocable, world-wide license to publish or reproduce this manuscript for U.S. Government purposes. 

The calculations were performed with the assistance of the large
language model ChatGPT (GPT-6, Open-AI) and confirmed
with Claude (Opus 5.5, Anthropic). Claude was also used to suggest
wording for parts of the manuscript.

\end{acknowledgments}

\appendix

%%%%%%%%%%%%%%%%%%%%%%%%%%%%%%%%%%%%%%%%%%%%%%%%%%%%%%%%%%%%%%%%%%%%%%%%
\section{Spin and angular-momentum recoupling}
\label{app:recoupling}

We evaluate the decay amplitudes with the angular-momentum
recoupling formula of Capstick and Roberts, Eq.~(A2) of
Ref.~\cite{Capstick:1992th}, which gives the transition amplitude
for $A\to B+C$ after transforming the initial and final baryon wave
functions to a basis in which the spectator degrees of freedom are
explicit. We use the decomposition~(\ref{eq:decomposition}),
\begin{equation}
 {\cal A}^{LS}(k)
 =
 \gamma\sum_\alpha
 c_\alpha F_\alpha C_\alpha^{LS} I_\alpha^L(k),
 \label{eq:A_full}
\end{equation}
with the notation of Sec.~\ref{sec:3P0}.

\subsection{Angular-momentum basis}

C\&R transform the conventional baryon coupling scheme to a basis
adapted to the spectator pair [Eqs.~(A3)--(A5) of
Ref.~\cite{Capstick:1992th}]:
\begin{align}
 {\bf J}_a &= {\bf L}_a+{\bf S}_a={\bm\ell}_a+{\bf s}_a,\\
 {\bf L}_a &= {\bf L}_{\lambda a}+{\bf L}_{\rho a}
      \equiv{\bm\ell}_a+{\bf L}_{\rho a},\\
 {\bf S}_a &= {\bf S}_{\rho a}+\tfrac12,\\
 {\bf s}_a &= {\bf J}_{\rho a}+\tfrac12
      ={\bf L}_{\rho a}+{\bf S}_{\rho a}+\tfrac12,
 \label{eq:A_coupling}
\end{align}
with analogous relations for the final baryon $B$. The first four
$6j$ symbols in Eq.~(A2) of Ref.~\cite{Capstick:1992th} perform this
transformation. The spin $S_{bc}$ and the orbital angular momenta
$L_{bc}$ and $L$ of Eq.~(A2) are internal summation variables. For
the channels considered here the mesons are in their ground states,
$L_c=0$. In this appendix, $\ell$ denotes the relative orbital
angular momentum between $B$ and $C$, which is called $L$ in the
main text.

The square bracket in Eq.~(A2) is not an ordinary Wigner $9j$
symbol. It is defined in Eq.~(A14) of Ref.~\cite{Capstick:1992th} as
\begin{equation}
 \left[
 \begin{array}{ccc}
 a&b&c\\
 d&e&f\\
 g&h&i
 \end{array}
 \right]
 =
 \hat c\,\hat f\,\hat g\,\hat h\,\hat i
 \left\{
 \begin{array}{ccc}
 a&b&c\\
 d&e&f\\
 g&h&i
 \end{array}
 \right\},
 \qquad
 \hat j=\sqrt{2j+1}.
 \label{eq:A_9j}
\end{equation}

\subsection{Reduced amplitudes}

For ratios in which the same spatial matrix element occurs in
numerator and denominator, we use the reduced
amplitude~(\ref{eq:reducedA}). If the two amplitudes refer to the
same final channel, the same relative orbital angular momentum, and
the same surviving spatial component of the initial wave function,
the spatial integral and the phase-space factor are common, and the
partial-width ratio is given by Eq.~(\ref{eq:cleanratio}). For
ratios between different final channels, such as $N\rho$ and
$\Delta\pi$, we quote only the ratio of squared reduced amplitudes,
summed over final charge states; spatial matrix elements and
phase-space factors still have to be included.

\subsection{Radially excited $56$-plet}

For $N(1440)\to N\rho$, the two spectator-spin components
$S_\rho=0$ and $S_\rho=1$ have to be added coherently. Evaluation of
Eq.~(A2) of Ref.~\cite{Capstick:1992th} gives, up to a common factor,
the spin-angular coefficients
\begin{equation}
\begin{array}{c|cc}
 & {}^2P_{1/2} & {}^4P_{1/2}\\ \hline
 S_\rho=0&-\dfrac12&-\sqrt2\\[2mm]
 S_\rho=1& \dfrac56&-\dfrac{\sqrt2}{3}
\end{array}.
\label{eq:A_Ropercoeff}
\end{equation}
With the flavor matrix elements $F_{S_\rho=0}=\nfr12$ and
$F_{S_\rho=1}=-\nfr16$ (Appendix~\ref{app:wavefunctions}), the
coherent sums are
\begin{align}
 \widetilde{\cal A}({}^2P_{1/2})
 &=
 \tfrac12\left(-\tfrac12\right)
 -\tfrac16\left(\tfrac56\right)
 =-\frac7{18},
 \\
 \widetilde{\cal A}({}^4P_{1/2})
 &=
 \tfrac12\left(-\sqrt2\right)
 -\tfrac16\left(-\tfrac{\sqrt2}{3}\right)
 =-\frac{4\sqrt2}{9},
\end{align}
and hence
\begin{equation}
 \frac{\Gamma[N(1440)\to N\rho({}^2P_{1/2})]}
      {\Gamma[N(1440)\to N\rho({}^4P_{1/2})]}
 =\frac{49}{128}.
 \label{eq:A_Roper}
\end{equation}
This example shows why the spin and flavor factors must not be
squared before the symmetry components have been added.

For $\Delta(1600)\to N\rho$, only the $S_\rho=1$ component
contributes, and Eq.~(A2) gives
\begin{equation}
 C({}^2P_{3/2})=-\frac13,\qquad
 C({}^4P_{3/2})=\frac{\sqrt5}{3},
\end{equation}
so that
\begin{equation}
 \frac{\Gamma[\Delta(1600)\to N\rho({}^2P_{3/2})]}
      {\Gamma[\Delta(1600)\to N\rho({}^4P_{3/2})]}
 =\frac15 .
 \label{eq:A_D1600}
\end{equation}

\subsection{The $[56,2_2^+]$ states}

For $N(1720)\to N\rho$, the coherent sum over the two spectator-spin
components gives
\begin{align}
 \widetilde{\cal A}({}^2P_{3/2})
 &= -\frac{7\sqrt6}{108}\,C,\\
 \widetilde{\cal A}({}^4P_{3/2})
 &=  \frac{2\sqrt{30}}{135}\,C ,
\end{align}
where $C$ contains the factors common to both amplitudes. Thus
\begin{equation}
 \frac{\Gamma[N(1720)\to N\rho({}^2P_{3/2})]}
      {\Gamma[N(1720)\to N\rho({}^4P_{3/2})]}
 =\frac{245}{64}.
 \label{eq:A_N1720}
\end{equation}

For $N(1680)$, angular-momentum conservation forbids
$N\rho({}^2P_{5/2})$. The reduced cross-channel ratios are
\begin{equation}
 \frac{|\widetilde{\cal A}[N\rho({}^4P_{5/2})]|^2}
      {|\widetilde{\cal A}[\Delta\pi({}^4P_{5/2})]|^2}
 =
 \frac{|\widetilde{\cal A}[N\rho({}^4F_{5/2})]|^2}
      {|\widetilde{\cal A}[\Delta\pi({}^4F_{5/2})]|^2}
 =\frac43 .
 \label{eq:A_N1680}
\end{equation}
These are ratios of reduced amplitudes, not of partial widths.

For the ${}^4 10[56,2_2^+]$ quartet, Eq.~(A2) with $L_a=2$ and
$S_a=3/2$ gives the same-channel ratios
\begin{align}
 \frac{\Gamma[\Delta(1910)\to N\rho({}^2P)]}
      {\Gamma[\Delta(1910)\to N\rho({}^4P)]}
 &=2,\nonumber\\
 \frac{\Gamma[\Delta(1920)\to N\rho({}^2P)]}
      {\Gamma[\Delta(1920)\to N\rho({}^4P)]}
 &=\frac5{16},\nonumber\\
 \frac{\Gamma[\Delta(1905)\to N\rho({}^2F)]}
      {\Gamma[\Delta(1905)\to N\rho({}^4F)]}
 &=\frac5{64},\nonumber\\
 \frac{\Gamma[\Delta(1950)\to N\rho({}^2F)]}
      {\Gamma[\Delta(1950)\to N\rho({}^4F)]}
 &=\frac13 .
 \label{eq:A_Dquartet}
\end{align}

\subsection{Mixed-symmetry $70$-plets}

For the $S$-wave decays of the $[70,1_1^-]$ states, the squared
reduced amplitudes, summed over final charge states, are in the ratios
\begin{align}
 \frac{|\widetilde{\cal A}[N(1520)\to N\rho({}^4S)]|^2}
      {|\widetilde{\cal A}[N(1520)\to\Delta\pi({}^4S)]|^2}
 &=\frac{25}{12},\nonumber\\
 \frac{|\widetilde{\cal A}[N(1700)\to N\rho({}^4S)]|^2}
      {|\widetilde{\cal A}[N(1700)\to\Delta\pi({}^4S)]|^2}
 &=\frac{1}{12},\label{eq:A_negative}\\
 \frac{|\widetilde{\cal A}[\Delta(1700)\to N\rho({}^4S)]|^2}
      {|\widetilde{\cal A}[\Delta(1700)\to\Delta\pi({}^4S)]|^2}
 &=\frac{2}{15}.\nonumber
\end{align}
These ratios compare different final channels and represent only
the spin-flavor--angular part of the amplitudes. The factor
$(25/12)/(1/12)=25$ between $N(1520)$ and $N(1700)$, however, is
independent of the spatial matrix element, since both states share
the same spatial wave function.

For the $[70,0_2^+]$ states we obtain, with the same normalization,
\begin{align}
 N(1710):&\quad
 \Delta\pi({}^4P):N\rho({}^2P):N\rho({}^4P)=1:\tfrac1{24}:\tfrac{25}{12},
 \nonumber\\
 \Delta(1750):&\quad
 \Delta\pi({}^4P):N\rho({}^2P):N\rho({}^4P)=1:\tfrac5{12}:\tfrac{2}{15}.
\end{align}

%%%%%%%%%%%%%%%%%%%%%%%%%%%%%%%%%%%%%%%%%%%%%%%%%%%%%%%%%%%%%%%%%%%%%%%%
\section{Spin-flavor and spatial wave functions}
\label{app:wavefunctions}

We choose quarks 1 and 2 as the spectator pair. This is convenient
for the C\&R recoupling formula, which is written in a basis in
which the angular momentum of the spectator pair is explicit.

\subsection{Jacobi momenta and spectator selection}

For three light quarks of equal mass we use the Jacobi momenta
\begin{equation}
 {\bf p}_\rho=\frac12({\bf p}_1-{\bf p}_2),
 \qquad
 {\bf p}_\lambda=
 \frac13({\bf p}_1+{\bf p}_2-2{\bf p}_3),
 \label{eq:B_jacobi}
\end{equation}
as in Eq.~(A8) of Ref.~\cite{Capstick:1992th}. Harmonic-oscillator
basis states are denoted by
\begin{equation}
 \phi_{n_\rho n_\lambda,\ell_\rho\ell_\lambda},
 \qquad
 N=2n_\rho+2n_\lambda+\ell_\rho+\ell_\lambda .
 \label{eq:B_HOnotation}
\end{equation}
For the explicit oscillator wave functions of the spectroscopy
calculation, C\&R use the normalized momenta of their Eq.~(A12),
${\bf p}'_\rho=({\bf p}_1-{\bf p}_2)/\sqrt2$ and
${\bf p}'_\lambda=({\bf p}_1+{\bf p}_2-2{\bf p}_3)/\sqrt6$. This
difference in normalization matters for absolute spatial matrix
elements, but not for the ratios considered here, in which the same
spatial integral occurs in numerator and denominator.

The spatial matrix element is denoted by $\epsilon$ in
Eqs.~(A6)--(A12) of Ref.~\cite{Capstick:1992th}. Since quarks 1
and 2 are spectators, the overlap factor ${\cal R}$ in Eq.~(A2)
requires the spectator quantum numbers to be conserved,
\begin{equation}
 n_{\rho a}=n_{\rho b},\qquad
 \ell_{\rho a}=\ell_{\rho b},\qquad
 S_{\rho a}=S_{\rho b},\qquad
 J_{\rho a}=J_{\rho b}.
 \label{eq:B_spectator}
\end{equation}
For a ground-state final baryon, $n_{\rho b}=\ell_{\rho b}=0$, and
only components of the initial wave function with
\begin{equation}
 n_{\rho a}=\ell_{\rho a}=0
 \label{eq:B_selection}
\end{equation}
contribute.

\subsection{Spin and flavor wave functions}

The mixed-symmetry spin wave functions are
\begin{align}
 \chi^\rho_{\frac12,\frac12}
 &=\frac{1}{\sqrt2}
   \left(\uparrow\downarrow\uparrow
        -\downarrow\uparrow\uparrow\right),
 \nonumber\\
 \chi^\lambda_{\frac12,\frac12}
 &=-\frac{1}{\sqrt6}
   \left(\uparrow\downarrow\uparrow
        +\downarrow\uparrow\uparrow
        -2\uparrow\uparrow\downarrow\right),
 \label{eq:B_spin12}
\end{align}
where $\rho$ and $\lambda$ denote states antisymmetric and symmetric,
respectively, under interchange of quarks 1 and 2. The totally
symmetric $S=3/2$ spin wave function is denoted by $\chi^S$. The
proton flavor wave functions are
\begin{align}
 \phi^\rho_p
 &=\frac{1}{\sqrt2}(udu-duu),
 \nonumber\\
 \phi^\lambda_p
 &=-\frac{1}{\sqrt6}(udu+duu-2uud),
 \label{eq:B_flavorN}
\end{align}
with analogous expressions for the neutron; the $\Delta$ flavor wave
functions $\phi^S$ are totally symmetric.

The spin-flavor wave functions of the $56$-plet are
\begin{equation}
 \Phi_{56}({}^{2}8)
 =
 \frac1{\sqrt2}
 \left(
  \phi^\rho\chi^\rho+
  \phi^\lambda\chi^\lambda
 \right),
 \qquad
 \Phi_{56}({}^{4}10)=\phi^S\chi^S .
 \label{eq:B_56}
\end{equation}
For the $70$-plet, the spin-flavor wave function has mixed symmetry
and is combined with the mixed-symmetry spatial wave functions
${\cal M}_S$ ($\lambda$ type) and ${\cal M}_A$ ($\rho$ type) to a
totally symmetric state. Since only ${\cal M}_S$ survives the
spectator selection for the states considered here, only the
$\lambda$-type spin-flavor combination enters:
\begin{align}
 {}^28:&\quad \frac1{\sqrt2}\left(\phi^\rho\chi^\rho-\phi^\lambda\chi^\lambda\right),
 \nonumber\\
 {}^48:&\quad \phi^\lambda\chi^S,
 \qquad
 {}^210:\quad \phi^S\chi^\lambda .
 \label{eq:B_70}
\end{align}
Within the ${}^28$ combination, the relative sign of the $\rho\rho$
and $\lambda\lambda$ terms is essential: the corresponding decay
amplitudes are added coherently before they are squared.

\subsection{Spatial wave functions}

Up to phase conventions, the spatial wave functions needed here are
the following.
For the first negative-parity band,
\begin{equation}
 [70,1^-_1]:
 \qquad
 {\cal M}_S=\phi_{00,01},
 \qquad
 {\cal M}_A=\phi_{00,10}.
 \label{eq:B_N1}
\end{equation}
For the radial excitations of the $N=2$ band,
\begin{align}
 [56,0^+_2]:&\quad {\cal S}=\frac1{\sqrt2}\left(\phi_{01,00}+\phi_{10,00}\right),
 \nonumber\\
 [70,0^+_2]:&\quad {\cal M}_S=\frac1{\sqrt2}\left(\phi_{01,00}-\phi_{10,00}\right),
 \qquad {\cal M}_A=\phi_{00,11}.
 \label{eq:B_radial}
\end{align}
For the $N=2$, $L=2$ symmetric wave function of the $[56,2_2^+]$,
\begin{equation}
 {\cal S}
 =
 \frac1{\sqrt2}
 \left(
  \phi_{00,02}+\phi_{00,20}
 \right).
 \label{eq:B_56L2}
\end{equation}
In each case the spectator condition~(\ref{eq:B_selection}) leaves
exactly one component: $\phi_{00,01}$ for $[70,1_1^-]$,
$\phi_{01,00}$ for $[56,0_2^+]$ and $[70,0_2^+]$, and $\phi_{00,02}$
for $[56,2_2^+]$. All states of a given multiplet therefore share the
same spatial integral; in particular, the four members of the
${}^{4}10[56,2_2^+]$ quartet differ only through the angular-momentum
recoupling in Eq.~(A2).

\subsection{Flavor matrix elements}

The flavor part of the pair-creation operator is a flavor singlet.
For the reference diagram we define
\begin{equation}
 F_\alpha=
 \left\langle
 \Phi_B^{\rm flavor}\Phi_C^{\rm flavor}
 \right|
 {\cal O}_{F}
 \left|
 \Phi_{A,\alpha}^{\rm flavor}
 \right\rangle ,
 \label{eq:B_Fdef}
\end{equation}
where $\alpha$ specifies the flavor symmetry of the spectator pair.
For the $N\to N\rho$ transitions, we find
\begin{equation}
 F_\rho=\frac12,\qquad
 F_\lambda=-\frac16 ,
 \qquad
 \frac{F_\rho}{F_\lambda}=-3.
 \label{eq:B_NrhoFlavor}
\end{equation}
The relative sign is essential, as the example of the $N(1440)$ in
Appendix~\ref{app:recoupling} shows.

\subsection{Cancellation of spatial matrix elements}

If two decay amplitudes have the same final hadrons, the same
relative orbital angular momentum $L$, and receive contributions
from the same oscillator component, they can be written as
\begin{equation}
 {\cal A}_i(k)
 =
 \gamma\,I^L(k)\,
 \widetilde{\cal A}_i ,
 \qquad i=1,2,
\end{equation}
and the common spatial integral and phase space cancel in
$\Gamma_1/\Gamma_2$, Eq.~(\ref{eq:cleanratio}). This applies to the
$N\rho$ spin ratios of $N(1440)$, $\Delta(1600)$, $N(1710)$,
$\Delta(1750)$, $N(1720)$, and of the ${}^{4}10[56,2_2^+]$ quartet.

Ratios between $N\rho$ and $\Delta\pi$, in contrast, compare
different final channels. Their reduced spin-flavor--angular factors
are useful tests of the $SU(6)\times O(3)$ structure, but the
spatial matrix elements, evaluated at different decay momenta, and
the phase-space factors differ. The values $25/12$, $1/12$, and
$2/15$ for the first negative-parity band and the value $4/3$ for
$N(1680)$ should therefore not be interpreted as partial-width
ratios.
\clearpage
\section{Supplemental Material to:\\
\boldmath The $^3P_0$ model and $N^*$ and $\Delta^*$ decays into $\Delta(1232)\pi$ and $N\rho$}

\author{V.D.~Burkert}\affiliation{Thomas Jefferson National Accelerator Facility, Newport News, Virginia 23606, USA}
\author{E.~Klempt}\affiliation{Thomas Jefferson National Accelerator Facility, Newport News, Virginia 23606, USA}
\affiliation{Helmholtz--Institut f\"ur Strahlen-- und Kernphysik, Universit\"at Bonn, 53115 Bonn, Germany}
\author{A.V.~Sarantsev}\affiliation{Helmholtz--Institut f\"ur Strahlen-- und Kernphysik, Universit\"at Bonn, 53115 Bonn, Germany}

\maketitle

This Supplemental Material documents the intermediate results of the reduced
$^3P_0$ amplitudes used in the paper. They were obtained with explicit
quark spin-flavor wave functions (Appendix~B of the paper).

\paragraph*{Conventions.}
Quarks 1 and 2 are spectators; quark 3 and the created antiquark form
the meson. The initial state has $M=J$ and isospin projection $+\tfrac12$
($N^{*+}$, $\Delta^{*+}$). Meson flavor states are
$\pi^+,\rho^+ = u\bar d$, $\pi^-,\rho^- = d\bar u$,
$\pi^0,\rho^0=(u\bar u-d\bar d)/\sqrt2$; the created pair is
$(u\bar u+d\bar d)/\sqrt2$. Only one spatial component of the initial
state survives the spectator selection; its reduced radial integral is
set to one. Common factors (pair-creation strength, color factor, the
factor 3 from the three equivalent diagrams, spatial normalization) are
omitted. The columns $S_\rho=0$ and $S_\rho=1$ give the contributions of
the two spectator spin components; their sum is the amplitude of the
given charge channel. The squared amplitudes summed over all charge
states refer to the total partial width of an isobar channel. Signs
depend on the phase conventions of the hadron states; only relative
signs within a row and the squared sums are physical.

\begin{table}[pb]
\caption{Ratios}
\begin{center}\renewcommand{\arraystretch}{1.3}
\begin{tabular}{llc}\toprule
State & Ratio & $|\widetilde{\cal A}_1|^2/|\widetilde{\cal A}_2|^2$\\\midrule
$N(1520)3/2^-$ & $N\rho$ ${}^4S$\,/\,$\Delta\pi$ ${}^4S$ & $25/12$\\
$N(1700)3/2^-$ & $N\rho$ ${}^4S$\,/\,$\Delta\pi$ ${}^4S$ & $1/12$\\
$\Delta(1700)3/2^-$ & $N\rho$ ${}^4S$\,/\,$\Delta\pi$ ${}^4S$ & $2/15$\\
$N(1440)1/2^+$ & $N\rho$ ${}^2P$\,/\,$N\rho$ ${}^4P$ & $49/128$\\
$\Delta(1600)3/2^+$ & $N\rho$ ${}^2P$\,/\,$N\rho$ ${}^4P$ & $1/5$\\
$N(1710) 1/2^+$ & $N\rho$ ${}^2P$\,/\,$\Delta\pi$ ${}^4P$ & $1/24$\\
$N(1710) 1/2^+$ & $N\rho$ ${}^4P$\,/\,$\Delta\pi$ ${}^4P$ & $25/12$\\
$N(1710) 1/2^+$ & $N\rho$ ${}^2P$\,/\,$N\rho$ ${}^4P$ & $1/50$\\
$\Delta(1750)1/2^+$ & $N\rho$ ${}^2P$\,/\,$\Delta\pi$ ${}^4P$ & $5/12$\\
$\Delta(1750)1/2^+$ & $N\rho$ ${}^4P$\,/\,$\Delta\pi$ ${}^4P$ & $2/15$\\
$\Delta(1750)1/2^+$ & $N\rho$ ${}^2P$\,/\,$N\rho$ ${}^4P$ & $25/8$\\
$N(1720)3/2^+$ & $N\rho$ ${}^2P$\,/\,$N\rho$ ${}^4P$ & $245/64$\\
$N(1680)5/2^+$ & $N\rho$ ${}^4P$\,/\,$\Delta\pi$ ${}^4P$ & $4/3$\\
$N(1680)5/2^+$ & $N\rho$ ${}^4F$\,/\,$\Delta\pi$ ${}^4F$ & $4/3$\\
$\Delta(1910)1/2^+$ & $N\rho$ ${}^2P$\,/\,$N\rho$ ${}^4P$ & $2$\\
$\Delta(1920)3/2^+$ & $N\rho$ ${}^2P$\,/\,$N\rho$ ${}^4P$ & $5/16$\\
$\Delta(1905)5/2^+$ & $N\rho$ ${}^2F$\,/\,$N\rho$ ${}^4F$ & $5/64$\\
$\Delta(1950)7/2^+$ & $N\rho$ ${}^2F$\,/\,$N\rho$ ${}^4F$ & $1/3$\\
\bottomrule\end{tabular}\vfill\end{center}
\vfill
\end{table}
\footnotesize
\begin{center}\renewcommand{\arraystretch}{1.0}
\begin{tabular}{lllccc}\toprule
\multicolumn{6}{c}{$N(1520) 3/2^-$: ${}^28[70,1_1^-]$}\\\midrule
Channel & Wave & Charge state & $S_\rho=0$ & $S_\rho=1$ & Sum\\\midrule
$\Delta\pi$ & ${}^4S$ & $\Delta^{++}\pi^-$ & $0$ & $\sqrt{2}/18$ & $\sqrt{2}/18$\\
$\Delta\pi$ & ${}^4S$ & $\Delta^{+}\pi^0$ & $0$ & $-\sqrt{3}/27$ & $-\sqrt{3}/27$\\
$\Delta\pi$ & ${}^4S$ & $\Delta^{0}\pi^+$ & $0$ & $-\sqrt{6}/54$ & $-\sqrt{6}/54$\\
$\Delta\pi$ & ${}^4D$ & $\Delta^{++}\pi^-$ & $0$ & $\sqrt{5}/18$ & $\sqrt{5}/18$\\
$\Delta\pi$ & ${}^4D$ & $\Delta^{+}\pi^0$ & $0$ & $-\sqrt{30}/54$ & $-\sqrt{30}/54$\\
$\Delta\pi$ & ${}^4D$ & $\Delta^{0}\pi^+$ & $0$ & $-\sqrt{15}/54$ & $-\sqrt{15}/54$\\
$N\rho$ & ${}^4S$ & $p\rho^0$ & $1/12$ & $1/108$ & $5/54$\\
$N\rho$ & ${}^4S$ & $n\rho^+$ & $\sqrt{2}/12$ & $\sqrt{2}/108$ & $5\sqrt{2}/54$\\
$N\rho$ & ${}^2D$ & $p\rho^0$ & $-\sqrt{10}/48$ & $5\sqrt{10}/432$ & $-\sqrt{10}/108$\\
$N\rho$ & ${}^2D$ & $n\rho^+$ & $-\sqrt{5}/24$ & $5\sqrt{5}/216$ & $-\sqrt{5}/54$\\
$N\rho$ & ${}^4D$ & $p\rho^0$ & $\sqrt{10}/24$ & $\sqrt{10}/216$ & $5\sqrt{10}/108$\\
$N\rho$ & ${}^4D$ & $n\rho^+$ & $\sqrt{5}/12$ & $\sqrt{5}/108$ & $5\sqrt{5}/54$\\
\midrule
\multicolumn{5}{l}{$\sum|\widetilde{\cal A}|^2$: $\Delta\pi$ ${}^4S$} & $1/81$\\
\multicolumn{5}{l}{$\sum|\widetilde{\cal A}|^2$: $\Delta\pi$ ${}^4D$} & $5/162$\\
\multicolumn{5}{l}{$\sum|\widetilde{\cal A}|^2$: $N\rho$ ${}^4S$} & $25/972$\\
\multicolumn{5}{l}{$\sum|\widetilde{\cal A}|^2$: $N\rho$ ${}^2D$} & $5/1944$\\
\multicolumn{5}{l}{$\sum|\widetilde{\cal A}|^2$: $N\rho$ ${}^4D$} & $125/1944$\\
\bottomrule
%\end{tabular}\vspace{-2mm}\end{center}
%\begin{center}\renewcommand{\arraystretch}{1.0}
%\begin{tabular}{lllccc}
\toprule
\multicolumn{6}{c}{$N(1700) 3/2^-$: ${}^48[70,1_1^-]$}\\\midrule
Channel & Wave & Charge state && $S_\rho=1$ & Sum\\\midrule
$\Delta\pi$ & ${}^4S$ & $\Delta^{++}\pi^-$ && $-\sqrt{5}/18$ & $-\sqrt{5}/18$\\
$\Delta\pi$ & ${}^4S$ & $\Delta^{+}\pi^0$ && $\sqrt{30}/54$ & $\sqrt{30}/54$\\
$\Delta\pi$ & ${}^4S$ & $\Delta^{0}\pi^+$ && $\sqrt{15}/54$ & $\sqrt{15}/54$\\
$\Delta\pi$ & ${}^4D$ & $\Delta^{++}\pi^-$ && $\sqrt{2}/9$ & $\sqrt{2}/9$\\
$\Delta\pi$ & ${}^4D$ & $\Delta^{+}\pi^0$ && $-2\sqrt{3}/27$ & $-2\sqrt{3}/27$\\
$\Delta\pi$ & ${}^4D$ & $\Delta^{0}\pi^+$ && $-\sqrt{6}/27$ & $-\sqrt{6}/27$\\
$N\rho$ & ${}^4S$ & $p\rho^0$ && $\sqrt{10}/108$ & $\sqrt{10}/108$\\
$N\rho$ & ${}^4S$ & $n\rho^+$ && $\sqrt{5}/54$ & $\sqrt{5}/54$\\
$N\rho$ & ${}^2D$ & $p\rho^0$ && $-1/108$ & $-1/108$\\
$N\rho$ & ${}^2D$ & $n\rho^+$ && $-\sqrt{2}/108$ & $-\sqrt{2}/108$\\
$N\rho$ & ${}^4D$ & $p\rho^0$ && $-1/27$ & $-1/27$\\
$N\rho$ & ${}^4D$ & $n\rho^+$ && $-\sqrt{2}/27$ & $-\sqrt{2}/27$\\
\midrule
\multicolumn{4}{l}{$\sum|\widetilde{\cal A}|^2$: $\Delta\pi$ ${}^4S$} && $5/162$\\
\multicolumn{4}{l}{$\sum|\widetilde{\cal A}|^2$: $\Delta\pi$ ${}^4D$} && $4/81$\\
\multicolumn{4}{l}{$\sum|\widetilde{\cal A}|^2$: $N\rho$ ${}^4S$} && $5/1944$\\
\multicolumn{4}{l}{$\sum|\widetilde{\cal A}|^2$: $N\rho$ ${}^2D$} && $1/3888$\\
\multicolumn{4}{l}{$\sum|\widetilde{\cal A}|^2$: $N\rho$ ${}^4D$} && $1/243$\\
\bottomrule
%\end{tabular}\vspace{-2mm}\end{center}
%\begin{center}\renewcommand{\arraystretch}{1.0}
%\begin{tabular}{lllccc}
\toprule
\multicolumn{6}{c}{$\Delta(1700) 3/2^-$: ${}^210[70,1_1^-]$}\\\midrule
Channel & Wave & Charge state && $S_\rho=1$ & Sum\\\midrule
$\Delta\pi$ & ${}^4S$ & $\Delta^{++}\pi^-$ && $-\sqrt{2}/18$ & $-\sqrt{2}/18$\\
$\Delta\pi$ & ${}^4S$ & $\Delta^{+}\pi^0$ && $-\sqrt{3}/54$ & $-\sqrt{3}/54$\\
$\Delta\pi$ & ${}^4S$ & $\Delta^{0}\pi^+$ && $-\sqrt{6}/27$ & $-\sqrt{6}/27$\\
$\Delta\pi$ & ${}^4D$ & $\Delta^{++}\pi^-$ && $-\sqrt{5}/18$ & $-\sqrt{5}/18$\\
$\Delta\pi$ & ${}^4D$ & $\Delta^{+}\pi^0$ && $-\sqrt{30}/108$ & $-\sqrt{30}/108$\\
$\Delta\pi$ & ${}^4D$ & $\Delta^{0}\pi^+$ && $-\sqrt{15}/27$ & $-\sqrt{15}/27$\\
$N\rho$ & ${}^4S$ & $p\rho^0$ & $-1/27$ && $-1/27$\\
$N\rho$ & ${}^4S$ & $n\rho^+$ && $\sqrt{2}/54$ & $\sqrt{2}/54$\\
$N\rho$ & ${}^2D$ & $p\rho^0$ && $-5\sqrt{10}/108$ & $-5\sqrt{10}/108$\\
$N\rho$ & ${}^2D$ & $n\rho^+$ && $5\sqrt{5}/108$ & $5\sqrt{5}/108$\\
$N\rho$ & ${}^4D$ & $p\rho^0$ && $-\sqrt{10}/54$ & $-\sqrt{10}/54$\\
$N\rho$ & ${}^4D$ & $n\rho^+$ && $\sqrt{5}/54$ & $\sqrt{5}/54$\\
\midrule
\multicolumn{4}{l}{$\sum|\widetilde{\cal A}|^2$: $\Delta\pi$ ${}^4S$} && $5/324$\\
\multicolumn{4}{l}{$\sum|\widetilde{\cal A}|^2$: $\Delta\pi$ ${}^4D$} && $25/648$\\
\multicolumn{4}{l}{$\sum|\widetilde{\cal A}|^2$: $N\rho$ ${}^4S$} && $1/486$\\
\multicolumn{4}{l}{$\sum|\widetilde{\cal A}|^2$: $N\rho$ ${}^2D$} && $125/3888$\\
\multicolumn{4}{l}{$\sum|\widetilde{\cal A}|^2$: $N\rho$ ${}^4D$} && $5/972$\\
\bottomrule\end{tabular}\vspace{-2mm}\end{center}

%%%%%%%%%%%%%%%%%%%%%%%%%%%%%%%%%%%%%%%%%%%%%%%%%%%%%%%%%%%%%%%%%%%

\begin{center}\renewcommand{\arraystretch}{1.0}
\begin{tabular}{lllccc}\toprule
\multicolumn{6}{c}{$N(1440)1/2^+$: ${}^28[56,0_2^+]$}\\\midrule
Channel & Wave & Charge state & $S_\rho=0$ & $S_\rho=1$ & Sum\\\midrule
$\Delta\pi$ & ${}^4P$ & $\Delta^{++}\pi^-$ & $0$ & $-\sqrt{3}/9$ & $-\sqrt{3}/9$\\
$\Delta\pi$ & ${}^4P$ & $\Delta^{+}\pi^0$ & $0$ & $\sqrt{2}/9$ & $\sqrt{2}/9$\\
$\Delta\pi$ & ${}^4P$ & $\Delta^{0}\pi^+$ & $0$ & $1/9$ & $1/9$\\
$N\rho$ & ${}^2P$ & $p\rho^0$ & $-\sqrt{3}/24$ & $-5\sqrt{3}/216$ & $-7\sqrt{3}/108$\\
$N\rho$ & ${}^2P$ & $n\rho^+$ & $-\sqrt{6}/24$ & $-5\sqrt{6}/216$ & $-7\sqrt{6}/108$\\
$N\rho$ & ${}^4P$ & $p\rho^0$ & $\sqrt{6}/12$ & $-\sqrt{6}/108$ & $2\sqrt{6}/27$\\
$N\rho$ & ${}^4P$ & $n\rho^+$ & $\sqrt{3}/6$ & $-\sqrt{3}/54$ & $4\sqrt{3}/27$\\
\midrule
\multicolumn{5}{l}{$\sum|\widetilde{\cal A}|^2$: $\Delta\pi$ ${}^4P$} & $2/27$\\
\multicolumn{5}{l}{$\sum|\widetilde{\cal A}|^2$: $N\rho$ ${}^2P$} & $49/1296$\\
\multicolumn{5}{l}{$\sum|\widetilde{\cal A}|^2$: $N\rho$ ${}^4P$} & $8/81$\\
\bottomrule
\toprule
\multicolumn{6}{c}{$\Delta(1600)3/2^+$: ${}^410[56,0_2^+]$}\\\midrule
Channel & Wave & Charge state && $S_\rho=1$ & Sum\\\midrule
$\Delta\pi$ & ${}^4P$ & $\Delta^{++}\pi^-$ && $\sqrt{30}/36$ & $\sqrt{30}/36$\\
$\Delta\pi$ & ${}^4P$ & $\Delta^{+}\pi^0$ && $\sqrt{5}/36$ & $\sqrt{5}/36$\\
$\Delta\pi$ & ${}^4P$ & $\Delta^{0}\pi^+$ && $\sqrt{10}/18$ & $\sqrt{10}/18$\\
$N\rho$ & ${}^2P$ & $p\rho^0$ && $-\sqrt{3}/27$ & $-\sqrt{3}/27$\\
$N\rho$ & ${}^2P$ & $n\rho^+$ && $\sqrt{6}/54$ & $\sqrt{6}/54$\\
$N\rho$ & ${}^4P$ & $p\rho^0$ && $-\sqrt{15}/27$ & $-\sqrt{15}/27$\\
$N\rho$ & ${}^4P$ & $n\rho^+$ && $\sqrt{30}/54$ & $\sqrt{30}/54$\\
\midrule
\multicolumn{4}{l}{$\sum|\widetilde{\cal A}|^2$: $\Delta\pi$ ${}^4P$} && $25/432$\\
\multicolumn{4}{l}{$\sum|\widetilde{\cal A}|^2$: $\Delta\pi$ ${}^4F$} && $0$\\
\multicolumn{4}{l}{$\sum|\widetilde{\cal A}|^2$: $N\rho$ ${}^2P$} && $1/162$\\
\multicolumn{4}{l}{$\sum|\widetilde{\cal A}|^2$: $N\rho$ ${}^4P$} && $5/162$\\
\multicolumn{4}{l}{$\sum|\widetilde{\cal A}|^2$: $N\rho$ ${}^4F$} && $0$\\
\bottomrule
\toprule
\multicolumn{6}{c}{$N(1710)1/2^+$: ${}^28[70,0_2^+]$}\\\midrule
Channel & Wave & Charge state & $S_\rho=0$ & $S_\rho=1$ & Sum\\\midrule
$\Delta\pi$ & ${}^4P$ & $\Delta^{++}\pi^-$ & $0$ & $\sqrt{3}/9$ & $\sqrt{3}/9$\\
$\Delta\pi$ & ${}^4P$ & $\Delta^{+}\pi^0$ & $0$ & $-\sqrt{2}/9$ & $-\sqrt{2}/9$\\
$\Delta\pi$ & ${}^4P$ & $\Delta^{0}\pi^+$ & $0$ & $-1/9$ & $-1/9$\\
$N\rho$ & ${}^2P$ & $p\rho^0$ & $-\sqrt{3}/24$ & $5\sqrt{3}/216$ & $-\sqrt{3}/54$\\
$N\rho$ & ${}^2P$ & $n\rho^+$ & $-\sqrt{6}/24$ & $5\sqrt{6}/216$ & $-\sqrt{6}/54$\\
$N\rho$ & ${}^4P$ & $p\rho^0$ & $\sqrt{6}/12$ & $\sqrt{6}/108$ & $5\sqrt{6}/54$\\
$N\rho$ & ${}^4P$ & $n\rho^+$ & $\sqrt{3}/6$ & $\sqrt{3}/54$ & $5\sqrt{3}/27$\\
\midrule
\multicolumn{5}{l}{$\sum|\widetilde{\cal A}|^2$: $\Delta\pi$ ${}^4P$} & $2/27$\\
\multicolumn{5}{l}{$\sum|\widetilde{\cal A}|^2$: $N\rho$ ${}^2P$} & $1/324$\\
\multicolumn{5}{l}{$\sum|\widetilde{\cal A}|^2$: $N\rho$ ${}^4P$} & $25/162$\\
\bottomrule
%\end{tabular}\end{center}
%\begin{center}\renewcommand{\arraystretch}{1.0}
%\begin{tabular}{lllcc}
\toprule
\multicolumn{6}{c}{$\Delta(1750)1/2^+$: ${}^210[70,0_2^+]$}\\\midrule
Channel & Wave & Charge state && $S_\rho=1$ & Sum\\\midrule
$\Delta\pi$ & ${}^4P$ & $\Delta^{++}\pi^-$ && $-\sqrt{3}/9$ & $-\sqrt{3}/9$\\
$\Delta\pi$ & ${}^4P$ & $\Delta^{+}\pi^0$ && $-\sqrt{2}/18$ & $-\sqrt{2}/18$\\
$\Delta\pi$ & ${}^4P$ & $\Delta^{0}\pi^+$ && $-2/9$ & $-2/9$\\
$N\rho$ & ${}^2P$ & $p\rho^0$ && $-5\sqrt{3}/54$ & $-5\sqrt{3}/54$\\
$N\rho$ & ${}^2P$ & $n\rho^+$ && $5\sqrt{6}/108$ & $5\sqrt{6}/108$\\
$N\rho$ & ${}^4P$ & $p\rho^0$ && $-\sqrt{6}/27$ & $-\sqrt{6}/27$\\
$N\rho$ & ${}^4P$ & $n\rho^+$ && $\sqrt{3}/27$ & $\sqrt{3}/27$\\
\midrule
\multicolumn{4}{l}{$\sum|\widetilde{\cal A}|^2$: $\Delta\pi$ ${}^4P$} && $5/54$\\
\multicolumn{4}{l}{$\sum|\widetilde{\cal A}|^2$: $N\rho$ ${}^2P$} && $25/648$\\
\multicolumn{4}{l}{$\sum|\widetilde{\cal A}|^2$: $N\rho$ ${}^4P$} && $1/81$\\
\bottomrule\end{tabular}\vspace{2mm}
\end{center}

\begin{center}\renewcommand{\arraystretch}{1.0}
\begin{tabular}{lllccc}\toprule
\multicolumn{6}{c}{$N(1720)3/2^+$: ${}^28[56,2_2^+]$}\\\midrule
Channel & Wave & Charge state & $S_\rho=0$ & $S_\rho=1$ & Sum\\\midrule
$\Delta\pi$ & ${}^4P$ & $\Delta^{++}\pi^-$ & $0$ & $-\sqrt{15}/90$ & $-\sqrt{15}/90$\\
$\Delta\pi$ & ${}^4P$ & $\Delta^{+}\pi^0$ & $0$ & $\sqrt{10}/90$ & $\sqrt{10}/90$\\
$\Delta\pi$ & ${}^4P$ & $\Delta^{0}\pi^+$ & $0$ & $\sqrt{5}/90$ & $\sqrt{5}/90$\\
$\Delta\pi$ & ${}^4F$ & $\Delta^{++}\pi^-$ & $0$ & $-\sqrt{210}/90$ & $-\sqrt{210}/90$\\
$\Delta\pi$ & ${}^4F$ & $\Delta^{+}\pi^0$ & $0$ & $\sqrt{35}/45$ & $\sqrt{35}/45$\\
$\Delta\pi$ & ${}^4F$ & $\Delta^{0}\pi^+$ & $0$ & $\sqrt{70}/90$ & $\sqrt{70}/90$\\
$N\rho$ & ${}^2P$ & $p\rho^0$ & $\sqrt{6}/48$ & $5\sqrt{6}/432$ & $7\sqrt{6}/216$\\
$N\rho$ & ${}^2P$ & $n\rho^+$ & $\sqrt{3}/24$ & $5\sqrt{3}/216$ & $7\sqrt{3}/108$\\
$N\rho$ & ${}^4P$ & $p\rho^0$ & $\sqrt{30}/120$ & $-\sqrt{30}/1080$ & $\sqrt{30}/135$\\
$N\rho$ & ${}^4P$ & $n\rho^+$ & $\sqrt{15}/60$ & $-\sqrt{15}/540$ & $2\sqrt{15}/135$\\
$N\rho$ & ${}^4F$ & $p\rho^0$ & $\sqrt{105}/60$ & $-\sqrt{105}/540$ & $2\sqrt{105}/135$\\
$N\rho$ & ${}^4F$ & $n\rho^+$ & $\sqrt{210}/60$ & $-\sqrt{210}/540$ & $2\sqrt{210}/135$\\
\midrule
\multicolumn{5}{l}{$\sum|\widetilde{\cal A}|^2$: $\Delta\pi$ ${}^4P$} & $1/270$\\
\multicolumn{5}{l}{$\sum|\widetilde{\cal A}|^2$: $\Delta\pi$ ${}^4F$} & $7/135$\\
\multicolumn{5}{l}{$\sum|\widetilde{\cal A}|^2$: $N\rho$ ${}^2P$} & $49/2592$\\
\multicolumn{5}{l}{$\sum|\widetilde{\cal A}|^2$: $N\rho$ ${}^4P$} & $2/405$\\
\multicolumn{5}{l}{$\sum|\widetilde{\cal A}|^2$: $N\rho$ ${}^4F$} & $28/405$\\
\bottomrule
\toprule
\multicolumn{6}{c}{$N(1680)5/2^+$: ${}^28[56,2_2^+]$}\\\midrule
Channel & Wave & Charge state & $S_\rho=0$ & $S_\rho=1$ & Sum\\\midrule
$\Delta\pi$ & ${}^4P$ & $\Delta^{++}\pi^-$ & $0$ & $-\sqrt{10}/30$ & $-\sqrt{10}/30$\\
$\Delta\pi$ & ${}^4P$ & $\Delta^{+}\pi^0$ & $0$ & $\sqrt{15}/45$ & $\sqrt{15}/45$\\
$\Delta\pi$ & ${}^4P$ & $\Delta^{0}\pi^+$ & $0$ & $\sqrt{30}/90$ & $\sqrt{30}/90$\\
$\Delta\pi$ & ${}^4F$ & $\Delta^{++}\pi^-$ & $0$ & $-\sqrt{210}/135$ & $-\sqrt{210}/135$\\
$\Delta\pi$ & ${}^4F$ & $\Delta^{+}\pi^0$ & $0$ & $2\sqrt{35}/135$ & $2\sqrt{35}/135$\\
$\Delta\pi$ & ${}^4F$ & $\Delta^{0}\pi^+$ & $0$ & $\sqrt{70}/135$ & $\sqrt{70}/135$\\
$N\rho$ & ${}^4P$ & $p\rho^0$ & $\sqrt{5}/20$ & $-\sqrt{5}/180$ & $2\sqrt{5}/45$\\
$N\rho$ & ${}^4P$ & $n\rho^+$ & $\sqrt{10}/20$ & $-\sqrt{10}/180$ & $2\sqrt{10}/45$\\
$N\rho$ & ${}^2F$ & $p\rho^0$ & $-\sqrt{21}/72$ & $-5\sqrt{21}/648$ & $-7\sqrt{21}/324$\\
$N\rho$ & ${}^2F$ & $n\rho^+$ & $-\sqrt{42}/72$ & $-5\sqrt{42}/648$ & $-7\sqrt{42}/324$\\
$N\rho$ & ${}^4F$ & $p\rho^0$ & $\sqrt{105}/90$ & $-\sqrt{105}/810$ & $4\sqrt{105}/405$\\
$N\rho$ & ${}^4F$ & $n\rho^+$ & $\sqrt{210}/90$ & $-\sqrt{210}/810$ & $4\sqrt{210}/405$\\
\midrule
\multicolumn{5}{l}{$\sum|\widetilde{\cal A}|^2$: $\Delta\pi$ ${}^4P$} & $1/45$\\
\multicolumn{5}{l}{$\sum|\widetilde{\cal A}|^2$: $\Delta\pi$ ${}^4F$} & $28/1215$\\
\multicolumn{5}{l}{$\sum|\widetilde{\cal A}|^2$: $N\rho$ ${}^4P$} & $4/135$\\
\multicolumn{5}{l}{$\sum|\widetilde{\cal A}|^2$: $N\rho$ ${}^2F$} & $343/11664$\\
\multicolumn{5}{l}{$\sum|\widetilde{\cal A}|^2$: $N\rho$ ${}^4F$} & $112/3645$\\
\bottomrule
\toprule
\multicolumn{6}{c}{$\Delta(1950)7/2^+$: ${}^410[56,2_2^+]$}\\\midrule
Channel & Wave & Charge state &\phantom{c}& $S_\rho=1$ & Sum\\\midrule
$\Delta\pi$ & ${}^4F$ & $\Delta^{++}\pi^-$ && $\sqrt{2}/12$ & $\sqrt{2}/12$\\
$\Delta\pi$ & ${}^4F$ & $\Delta^{+}\pi^0$ && $\sqrt{3}/36$ & $\sqrt{3}/36$\\
$\Delta\pi$ & ${}^4F$ & $\Delta^{0}\pi^+$ && $\sqrt{6}/18$ & $\sqrt{6}/18$\\
$N\rho$ & ${}^2F$ & $p\rho^0$ && $-\sqrt{3}/27$ & $-\sqrt{3}/27$\\
$N\rho$ & ${}^2F$ & $n\rho^+$ && $\sqrt{6}/54$ & $\sqrt{6}/54$\\
$N\rho$ & ${}^4F$ & $p\rho^0$ && $-1/9$ & $-1/9$\\
$N\rho$ & ${}^4F$ & $n\rho^+$ && $\sqrt{2}/18$ & $\sqrt{2}/18$\\
\midrule
\multicolumn{4}{l}{$\sum|\widetilde{\cal A}|^2$: $\Delta\pi$ ${}^4F$} && $5/144$\\
\multicolumn{4}{l}{$\sum|\widetilde{\cal A}|^2$: $\Delta\pi$ ${}^4H$} && $0$\\
\multicolumn{4}{l}{$\sum|\widetilde{\cal A}|^2$: $N\rho$ ${}^2F$} && $1/162$\\
\multicolumn{4}{l}{$\sum|\widetilde{\cal A}|^2$: $N\rho$ ${}^4F$} && $1/54$\\
\multicolumn{4}{l}{$\sum|\widetilde{\cal A}|^2$: $N\rho$ ${}^4H$} && $0$\\
\bottomrule\end{tabular}
\end{center}

\begin{center}\renewcommand{\arraystretch}{1.0}
\begin{tabular}{lllcc}\toprule
\multicolumn{5}{c}{$\Delta(1905)5/2^+$: ${}^410[56,2_2^+]$}\\\midrule
Channel & Wave & Charge state & $S_\rho=1$ & Sum\\\midrule
$\Delta\pi$ & ${}^4P$ & $\Delta^{++}\pi^-$ & $-\sqrt{35}/60$ & $-\sqrt{35}/60$\\
$\Delta\pi$ & ${}^4P$ & $\Delta^{+}\pi^0$ & $-\sqrt{210}/360$ & $-\sqrt{210}/360$\\
$\Delta\pi$ & ${}^4P$ & $\Delta^{0}\pi^+$ & $-\sqrt{105}/90$ & $-\sqrt{105}/90$\\
$\Delta\pi$ & ${}^4F$ & $\Delta^{++}\pi^-$ & $4\sqrt{15}/135$ & $4\sqrt{15}/135$\\
$\Delta\pi$ & ${}^4F$ & $\Delta^{+}\pi^0$ & $2\sqrt{10}/135$ & $2\sqrt{10}/135$\\
$\Delta\pi$ & ${}^4F$ & $\Delta^{0}\pi^+$ & $8\sqrt{5}/135$ & $8\sqrt{5}/135$\\
$N\rho$ & ${}^4P$ & $p\rho^0$ & $\sqrt{70}/90$ & $\sqrt{70}/90$\\
$N\rho$ & ${}^4P$ & $n\rho^+$ & $-\sqrt{35}/90$ & $-\sqrt{35}/90$\\
$N\rho$ & ${}^2F$ & $p\rho^0$ & $-\sqrt{6}/81$ & $-\sqrt{6}/81$\\
$N\rho$ & ${}^2F$ & $n\rho^+$ & $\sqrt{3}/81$ & $\sqrt{3}/81$\\
$N\rho$ & ${}^4F$ & $p\rho^0$ & $-8\sqrt{30}/405$ & $-8\sqrt{30}/405$\\
$N\rho$ & ${}^4F$ & $n\rho^+$ & $8\sqrt{15}/405$ & $8\sqrt{15}/405$\\
\midrule
\multicolumn{4}{l}{$\sum|\widetilde{\cal A}|^2$: $\Delta\pi$ ${}^4P$} & $7/288$\\
\multicolumn{4}{l}{$\sum|\widetilde{\cal A}|^2$: $\Delta\pi$ ${}^4F$} & $8/243$\\
\multicolumn{4}{l}{$\sum|\widetilde{\cal A}|^2$: $N\rho$ ${}^4P$} & $7/540$\\
\multicolumn{4}{l}{$\sum|\widetilde{\cal A}|^2$: $N\rho$ ${}^2F$} & $1/729$\\
\multicolumn{4}{l}{$\sum|\widetilde{\cal A}|^2$: $N\rho$ ${}^4F$} & $64/3645$\\
\bottomrule
\toprule
\multicolumn{5}{c}{$\Delta(1920)3/2^+$: ${}^410[56,2_2^+]$}\\\midrule
Channel & Wave & Charge state & $S_\rho=1$ & Sum\\\midrule
$\Delta\pi$ & ${}^4P$ & $\Delta^{++}\pi^-$ & $-\sqrt{15}/45$ & $-\sqrt{15}/45$\\
$\Delta\pi$ & ${}^4P$ & $\Delta^{+}\pi^0$ & $-\sqrt{10}/90$ & $-\sqrt{10}/90$\\
$\Delta\pi$ & ${}^4P$ & $\Delta^{0}\pi^+$ & $-2\sqrt{5}/45$ & $-2\sqrt{5}/45$\\
$\Delta\pi$ & ${}^4F$ & $\Delta^{++}\pi^-$ & $\sqrt{210}/180$ & $\sqrt{210}/180$\\
$\Delta\pi$ & ${}^4F$ & $\Delta^{+}\pi^0$ & $\sqrt{35}/180$ & $\sqrt{35}/180$\\
$\Delta\pi$ & ${}^4F$ & $\Delta^{0}\pi^+$ & $\sqrt{70}/90$ & $\sqrt{70}/90$\\
$N\rho$ & ${}^2P$ & $p\rho^0$ & $-\sqrt{6}/54$ & $-\sqrt{6}/54$\\
$N\rho$ & ${}^2P$ & $n\rho^+$ & $\sqrt{3}/54$ & $\sqrt{3}/54$\\
$N\rho$ & ${}^4P$ & $p\rho^0$ & $2\sqrt{30}/135$ & $2\sqrt{30}/135$\\
$N\rho$ & ${}^4P$ & $n\rho^+$ & $-2\sqrt{15}/135$ & $-2\sqrt{15}/135$\\
$N\rho$ & ${}^4F$ & $p\rho^0$ & $-\sqrt{105}/135$ & $-\sqrt{105}/135$\\
$N\rho$ & ${}^4F$ & $n\rho^+$ & $\sqrt{210}/270$ & $\sqrt{210}/270$\\
\midrule
\multicolumn{4}{l}{$\sum|\widetilde{\cal A}|^2$: $\Delta\pi$ ${}^4P$} & $1/54$\\
\multicolumn{4}{l}{$\sum|\widetilde{\cal A}|^2$: $\Delta\pi$ ${}^4F$} & $7/432$\\
\multicolumn{4}{l}{$\sum|\widetilde{\cal A}|^2$: $N\rho$ ${}^2P$} & $1/324$\\
\multicolumn{4}{l}{$\sum|\widetilde{\cal A}|^2$: $N\rho$ ${}^4P$} & $4/405$\\
\multicolumn{4}{l}{$\sum|\widetilde{\cal A}|^2$: $N\rho$ ${}^4F$} & $7/810$\\
\bottomrule
\toprule
\multicolumn{5}{c}{$\Delta(1910)1/2^+$: ${}^410[56,2_2^+]$}\\\midrule
Channel & Wave & Charge state & $S_\rho=1$ & Sum\\\midrule
$\Delta\pi$ & ${}^4P$ & $\Delta^{++}\pi^-$ & $-\sqrt{3}/36$ & $-\sqrt{3}/36$\\
$\Delta\pi$ & ${}^4P$ & $\Delta^{+}\pi^0$ & $-\sqrt{2}/72$ & $-\sqrt{2}/72$\\
$\Delta\pi$ & ${}^4P$ & $\Delta^{0}\pi^+$ & $-1/18$ & $-1/18$\\
$N\rho$ & ${}^2P$ & $p\rho^0$ & $-\sqrt{3}/27$ & $-\sqrt{3}/27$\\
$N\rho$ & ${}^2P$ & $n\rho^+$ & $\sqrt{6}/54$ & $\sqrt{6}/54$\\
$N\rho$ & ${}^4P$ & $p\rho^0$ & $\sqrt{6}/54$ & $\sqrt{6}/54$\\
$N\rho$ & ${}^4P$ & $n\rho^+$ & $-\sqrt{3}/54$ & $-\sqrt{3}/54$\\
\midrule
\multicolumn{4}{l}{$\sum|\widetilde{\cal A}|^2$: $\Delta\pi$ ${}^4P$} & $5/864$\\
\multicolumn{4}{l}{$\sum|\widetilde{\cal A}|^2$: $N\rho$ ${}^2P$} & $1/162$\\
\multicolumn{4}{l}{$\sum|\widetilde{\cal A}|^2$: $N\rho$ ${}^4P$} & $1/324$\\
\bottomrule\end{tabular}
\end{center}

\end{document}